\documentclass[aps,pra,reprint,superscriptaddress,amsmath,amssymb,floatfix]{revtex4-2}

\usepackage{iftex}
\ifPDFTeX
    \usepackage[utf8]{inputenc}
\fi
\usepackage[T1]{fontenc}
\usepackage{lmodern}
\usepackage[english]{babel}
\usepackage{bm}
\usepackage{dsfont}
\usepackage{graphicx}
\usepackage{microtype}
\usepackage{pgfplots}
\pgfplotsset{compat=1.18}
\usepackage[
    colorlinks=true,
    linkcolor=ink,
    citecolor=ink,
    urlcolor=ink,
    pdftitle={Projective Constrained Quantum Imaginary-Time Evolution},
    pdfauthor={Luis Cort Barrada, Daniele Cuomo, Robert van Leeuwen, and Michał Studziński},
]{hyperref}
\usepackage{algpseudocode}
\newcounter{algorithm}
\usepackage[nameinlink,noabbrev]{cleveref}

\makeatletter
\let\auto@bib@innerbib\@empty
\let\write@bibliographystyle\relax
\let\@bibdataout@init\relax
\makeatother

\crefname{section}{Sec.}{Secs.}
\Crefname{section}{Section}{Sections}
\crefname{subsection}{Sec.}{Secs.}
\Crefname{subsection}{Section}{Sections}
\crefname{subsubsection}{Sec.}{Secs.}
\Crefname{subsubsection}{Section}{Sections}
\crefname{appendix}{Appendix}{Appendices}
\Crefname{appendix}{Appendix}{Appendices}
\crefname{equation}{Eq.}{Eqs.}
\Crefname{equation}{Equation}{Equations}
\crefname{figure}{Fig.}{Figs.}
\Crefname{figure}{Figure}{Figures}
\crefname{algorithm}{Algorithm}{Algorithms}
\Crefname{algorithm}{Algorithm}{Algorithms}

\DeclareMathOperator{\sech}{sech}
\newcommand{\tx}{\hat\tau_x}
\newcommand{\ty}{\hat\tau_y}
\newcommand{\tz}{\hat\tau_z}
\newcommand{\btau}{\hat{\boldsymbol{\tau}}}
\newcommand{\eloss}{\mathcal E}
\newcommand{\App}{\hat A_{\mathrm{app}}}
\newcommand{\gzero}{\hat A_\star(0)}
\newcommand{\gplus}{\hat A_\star^{\alpha_\star}}
\newcommand{\rex}{\mathbf r_{\mathrm{ex}}}
\newcommand{\rno}{\mathbf r_{\mathrm{ord}}}
\newcommand{\Eord}{E_{\mathrm{ord}}}
\newcommand{\eord}{\mathcal E_{\mathrm{ord}}}
\newcommand{\vel}{\mathbf v}
\newcommand{\rv}{\mathbf r}
\newcommand{\gv}{\mathbf a}
\newcommand{\ketp}{|\Psi\rangle}
\newcommand{\dd}{\mathrm{d}}
\newcommand{\ii}{\mathrm{i}}
\newcommand{\Id}{\mathds{1}}
\newcommand{\Hil}{\mathcal{H}}
\newcommand{\Mb}{\mathcal{M}_{\bm b}}
\newcommand{\Aset}{\mathcal{A}}
\newcommand{\inner}[2]{\left\langle #1 \middle| #2 \right\rangle}

\definecolor{ink}{HTML}{183953}
\definecolor{cOrd}{HTML}{B44B15}
\definecolor{cPlus}{HTML}{007770}
\definecolor{cEx}{HTML}{253D5D}
\definecolor{cCenter}{HTML}{865C99}

\newcommand{\spinheight}{3.2cm}
\pgfplotsset{
  spinaxis/.style={width=.473\linewidth,height=\spinheight,
    axis lines=left,axis line style={-,draw=black!48},
    ymajorgrids=true,grid style={black!11},tick align=outside,
    tick style={black!45},ticklabel style={font=\footnotesize},
    scaled ticks=false,minor tick num=0,
    label style={font=\small},axis on top=false,
    xlabel={$J\tau$},xlabel style={yshift=3pt},
    title style={font=\small\sffamily\bfseries,color=ink,
                at={(axis description cs:0,1.04)},anchor=south west,inner sep=0pt},
    xmin=0,xmax=1.6,xtick={0,.4,.8,1.2,1.6},
    enlarge x limits=false,clip=true,no markers}}
\tikzset{
  spinex/.style={color=cEx,densely dotted,line width=1.55pt,no marks},
  spinplus/.style={color=cPlus,line width=1.2pt,no marks},
  spinord/.style={color=cOrd,dashed,line width=1.1pt,no marks},
  spincenter/.style={color=cCenter,dashdotted,line width=1.05pt,no marks}
}
\newcommand{\sampleline}[1]{\tikz[baseline=-.5ex]\draw[#1] (0,0)--(.66,0);\enspace}
\newcommand{\pairkey}{\small
  \sampleline{spinex}Exact\quad
  \sampleline{spinplus}With \(\Id\)\quad
  \sampleline{spinord}Without \(\Id\)\quad
  \sampleline{spincenter}Centered after fitting}
\newcommand{\spinpanel}[2]{\begin{tikzpicture}\begin{axis}[spinaxis,#1,height=\spinheight]
  #2\end{axis}\end{tikzpicture}}

\begin{document}

\title{Projective Constrained Quantum Imaginary-Time Evolution}

\author{Luis Cort Barrada}
\affiliation{International Centre for Theory of Quantum Technologies, University of Gda\'nsk, 80-309 Gda\'nsk, Poland}
\author{Daniele Cuomo}
\affiliation{Department of Physics, P.O. Box 35, FI-40014 University of Jyv\"askyl\"a, Finland}
\author{Robert van Leeuwen}
\affiliation{Department of Physics, P.O. Box 35, FI-40014 University of Jyv\"askyl\"a, Finland}
\author{Micha{\l} Studzi\'nski}
\affiliation{International Centre for Theory of Quantum Technologies, University of Gda\'nsk, 80-309 Gda\'nsk, Poland}

\begin{abstract}
Shifting a Hermitian generator by a multiple of the identity changes only the global phase of a quantum state and leaves all observables invariant. Yet when imaginary-time evolution is approximated by a restricted pool of unitary generators, optimizing that phase rate jointly with the generator coefficients can alter the physical trajectory, and even the limiting state. Starting from the constrained imaginary-time dynamics of Ref.~\cite{Penz2025}, which preserve prescribed expectation values, we derive a projective variational principle for constrained quantum imaginary-time evolution (CQITE) via Duhamel's identity, state the resulting hybrid algorithm, and prove that joint phase optimization strictly reduces the local state-derivative error if and only if the zero-phase optimal generator has nonzero expectation value. In an analytically solvable two-spin XXZ model, this freedom can accelerate descent along an orbit or lift a spurious conservation law, raising the limiting ground-state fidelity from \(4/5\) to unity with the same two spin operators. For a linear \(\mathrm H_4\) chain with three prescribed orbital occupations, one-body rotations cannot reach the ground state from our initial state because they preserve the spectrum of the one-particle density matrix. Adding two-body generators recovers the ground-state energy numerically. Without constraints, the method reduces to projective QITE.
\end{abstract}

\maketitle
\section{Introduction}
\label{sec:introduction}

Finding the lowest-energy quantum state compatible with prescribed expectation values is a recurring task in quantum chemistry and many-body physics, exemplified by Levy's constrained search over wave functions with a given electron density~\cite{Levy1979}. Fixing the mean of a conserved observable can allow superpositions across symmetry sectors. In variational quantum algorithms, such constraints are commonly handled by adding penalty terms~\cite{Ryabinkin2019,Kuroiwa2021}, imposing equality constraints directly as in density-constrained variational eigensolvers~\cite{Pemmaraju2022}, or restricting circuits to a chosen symmetry sector~\cite{Gard2020}. An alternative starts from normalized imaginary-time evolution, \(|\Psi(\tau)\rangle = e^{-\tau\hat H}|\Psi_0\rangle / \|e^{-\tau\hat H}|\Psi_0\rangle\|\), and adds state-dependent Lagrange multipliers so that prescribed commuting expectations stay constant as the energy descends~\cite{Penz2025}.

Quantum imaginary-time evolution (QITE) approximates a normalized nonunitary step by a unitary transformation fitted to the current state~\cite{Motta2020,Huang2023}. Variational QITE (VQITE) applies McLachlan's principle~\cite{McLachlan1964} to a parameterized state~\cite{McArdle2019,Yuan2019}, whose ansatz can grow adaptively~\cite{Gomes2021}. Operator-projected VQITE matches the evolution of selected observables~\cite{Anuar2026}. In a companion study~\cite{CuomoKrylov2026}, we introduced constrained quantum imaginary-time evolution (CQITE) and built static operator pools from truncated Krylov hierarchies of nested anticommutators with \(\hat H\). Here we take the operator pool as given and ask a simple question: shifting any fixed Hermitian generator by a scalar changes only the global phase, so can varying that phase rate jointly with the pool coefficients actually change the physical state reached by the evolution?

An independent global-phase parameter is already familiar in variational imaginary-time simulation~\cite{McArdle2019,Zoufal2021}: eliminating the phase rate variationally~\cite{Yuan2019,Zoufal2023} yields the pure-state Fubini--Study metric~\cite{Provost1980,Anandan1990} underlying quantum natural gradient~\cite{Stokes2020}, and reproduces the equations obtained by fitting the pure-state density matrix directly~\cite{Gomes2021}. Here we quantify the exact difference between fixing the phase rate to zero and optimizing it jointly with the generator. We prove that joint optimization strictly reduces the squared error in the state-vector derivative if and only if the zero-phase optimal generator has a nonzero expectation value in the current state, a condition that can hold even for traceless operator pools. Whenever both tangents preserve the constraints to first order, the resulting gain in the instantaneous energy-descent rate equals twice this error reduction.

Combining expectation-value constraints with a restricted operator pool also involves a geometric choice. Rather than projecting directly onto the constraint-preserving tangent space of a variational manifold~\cite{Hackl2020}, CQITE computes the exact constrained imaginary-time tangent in the full state space and then projects it onto the unitary directions accessible with the pool. The resulting covariance system defines a unique projected tangent even when the generator coefficients are nonunique. Because this second projection can shift the target expectations at first order, finite-step circuits generally require a restoration step unless the pool preserves the constraints automatically. Using Duhamel's identity, we bound the Bures distance to the exact constrained trajectory in terms of the residual along the exact path, separating projection, product-formula, and constraint-restoration errors.

The two-spin XXZ model isolates the effect of the phase rate because every generator we use preserves the zero-magnetization sector. Analytical solutions show that joint phase optimization can either speed up evolution along a fixed orbit or break an artificial conservation law created by the zero-phase fit, raising the limiting ground-state fidelity from \(4/5\) to unity using the same two spin operators (\cref{fig:spinlimits}). For a linear \(\mathrm H_4\) chain with fixed orbital occupations, we ask how the choice of generators restricts the states we can reach. One-body rotations preserve the eigenvalues of the one-particle density matrix and cannot reach the ground state from our initial state. Adding two-body generators recovers the ground-state energy numerically.

\Cref{sec:constrained-search-exact-flow} presents the exact constrained flow and its Hermitian generator, \cref{sec:projective-cqite} derives the projective variational principle and phase-optimization hierarchy, and \cref{sec:cqite-implementation} gives the operator-pool equations and hybrid algorithm, then analyzes finite-step errors. \Cref{sec:spin-application} (with Appendix~\ref{app:two-spin-xxz}) treats the two-spin XXZ model, \cref{sec:applications} benchmarks linear \(\mathrm H_4\), and \cref{sec:conclusions} concludes.
\section{Constrained search and imaginary-time dynamics}
\label{sec:constrained-search-exact-flow}
\subsection{Construction and properties of the exact constrained flow}
\label{subsec:exact-constrained-flow}

Let \(\Hil\) be a finite-dimensional Hilbert space with inner product \(\inner{\cdot}{\cdot}\) anti-linear in its first argument and linear in its second, and let \(\{\hat B_i\}_{i=1}^{m}\) be mutually commuting self-adjoint operators (the local flow equations require only self-adjointness). For a normalized state \(\Psi\in\Hil\) and operator \(\hat O\), write \(\langle\hat O\rangle_\Psi:=\inner{\Psi}{\hat O\Psi}\) and \(\Delta\hat O:=\hat O-\langle\hat O\rangle_\Psi\Id\). We seek the minimum energy \(\min_{\Psi\in\Mb}\langle\hat H\rangle_\Psi\) over the constraint set \(\Mb:=\{\Psi\in\Hil \mid \|\Psi\|^2=1,\;\bm g(\Psi)=\bm b\}\). Here \(\bm g(\Psi):=(\langle\hat B_1\rangle_\Psi,\ldots,\langle\hat B_m\rangle_\Psi)\in\mathbb R^m\) collects the constrained expectation values, and \(\bm b\in\mathbb R^m\) is the vector of prescribed expectation values.

For a self-adjoint Hamiltonian \(\hat H\) and real Lagrange multipliers \(\beta_i(\tau)\), define \(\hat G(\tau)=\hat H+\sum_{i=1}^{m}\beta_i(\tau)\hat B_i\). Given an initial state \(|\Psi(\tau_0)\rangle = |\Psi_0\rangle \in \Mb\), we assume that the following constrained imaginary-time evolution~\cite{Penz2025} admits a differentiable solution on the interval under consideration:
\begin{equation}
-\frac{\dd}{\dd\tau}|\Psi(\tau)\rangle = \Delta\hat G(\tau)|\Psi(\tau)\rangle.
\label{eq:exact-constrained-imaginary-time}
\end{equation}
The state remains normalized throughout the evolution, since \(\frac{\dd}{\dd\tau}\langle\Psi|\Psi\rangle = -2\langle\Delta\hat G\rangle_{\Psi}=0\). Enforcing the constraints implies \(\frac{\dd}{\dd\tau}\langle\hat B_i\rangle_{\Psi} = -\langle\{\Delta\hat G,\Delta\hat B_i\}\rangle_{\Psi} = 0\) for \(i=1,\ldots,m\). This gives the real linear system
\begin{equation}
\sum_{j=1}^{m}\mathcal G_{ij}(\Psi)\,\beta_j(\Psi) = \gamma_i(\Psi),
\label{eq:constraint-multiplier-system}
\end{equation}
where \(\mathcal G_{ij}(\Psi):=\operatorname{Re}\inner{\Delta\hat B_i\Psi}{\Delta\hat B_j\Psi}\) and \(\gamma_i(\Psi):=-\operatorname{Re}\inner{\Delta\hat H\Psi}{\Delta\hat B_i\Psi}\) for \(i,j=1,\ldots,m\). We now define the vector \(\bm\beta:=(\beta_i)_{i=1}^{m}\), the matrix \(\mathcal G:=(\mathcal G_{ij})_{i,j=1}^{m}\), and the vector \(\bm\gamma:=(\gamma_i)_{i=1}^{m}\). In this notation, \cref{eq:constraint-multiplier-system} reads \(\mathcal G(\Psi)\bm\beta(\Psi)=\bm\gamma(\Psi)\). We also write \(\Delta\hat{\bm B}:=(\Delta\hat B_i)_{i=1}^{m}\) for the vector of centered constraint operators. Anticommutators and expectation values involving this operator vector are understood componentwise. The real covariance matrix \(\mathcal G(\Psi)\) is symmetric and positive semidefinite. For any real vector \(\bm z\in\ker\mathcal G(\Psi)\), \(0=\bm z^{\mathsf T}\mathcal G(\Psi)\bm z=\|(\bm z^{\mathsf T}\Delta\hat{\bm B})|\Psi\rangle\|^2\), so \((\bm z^{\mathsf T}\Delta\hat{\bm B})|\Psi\rangle=0\) and hence \(\bm z^{\mathsf T}\bm\gamma(\Psi)=-\operatorname{Re}\inner{\Delta\hat H\Psi}{(\bm z^{\mathsf T}\Delta\hat{\bm B})\Psi}=0\). Thus \(\bm\gamma(\Psi)\in(\ker\mathcal G(\Psi))^\perp=\operatorname{Im}\mathcal G(\Psi)\), so \cref{eq:constraint-multiplier-system} is always solvable~\cite{Penz2025}. The Moore--Penrose pseudoinverse gives the minimum-norm solution \(\bm\beta(\Psi)=\mathcal G^+(\Psi)\bm\gamma(\Psi)\). Every other solution has the form \(\bm\beta'(\Psi)=\bm\beta(\Psi)+\bm z\), with \(\bm z\in\ker\mathcal G(\Psi)\). The corresponding centered generators satisfy \(\Delta\hat G'[\Psi]|\Psi\rangle=\Delta\hat G[\Psi]|\Psi\rangle+(\bm z^{\mathsf T}\Delta\hat{\bm B})|\Psi\rangle=\Delta\hat G[\Psi]|\Psi\rangle\), so the constrained tangent is unique even when the multipliers are not. This pointwise uniqueness does not guarantee continuity of the velocity or the existence of differentiable solutions where \(\mathcal G(\Psi)\) is singular. Along the differentiable solution assumed above, \cref{eq:constraint-multiplier-system} ensures exact constraint conservation.

Using \(\Delta\hat H = \Delta\hat G - \bm\beta^{\mathsf T}\Delta\hat{\bm B}\) and \(\langle\{\Delta\hat G,\Delta\hat{\bm B}\}\rangle_\Psi=\bm 0\), the energy is nonincreasing:
\begin{equation}
\begin{aligned}
\frac{\dd}{\dd\tau}\langle\hat H\rangle_{\Psi}
&= -\langle\{\Delta\hat G,\Delta\hat H\}\rangle_{\Psi} \\
&= -2\langle(\Delta\hat G)^2\rangle_{\Psi}
   +\bm\beta^{\mathsf T}\langle\{\Delta\hat G,\Delta\hat{\bm B}\}\rangle_{\Psi} \\
&= -2\bigl\|\Delta\hat G|\Psi\rangle\bigr\|^2 \leq 0,
\end{aligned}
\label{eq:constrained-energy-descent}
\end{equation}
decreasing strictly whenever \(\Delta\hat G|\Psi\rangle\neq 0\). If \(\Psi:[\tau_0,\infty)\to\Mb\) is a differentiable solution of \cref{eq:exact-constrained-imaginary-time} whose tangent \(-\Delta\hat G[\Psi]|\Psi\rangle\) is continuous on the trajectory closure (e.g., at constant rank of \(\mathcal G\)), then integrating \cref{eq:constrained-energy-descent} gives \(\int_{\tau_0}^\infty\|\Delta\hat G|\Psi\rangle\|^2\dd\tau<\infty\) because \(\langle\hat H\rangle_\Psi\) is bounded below. Hence there are times \(\tau_k\to\infty\) for which \(\|\dot\Psi(\tau_k)\|\to0\). Compactness of \(\Mb\) and continuity of the tangent then yield a stationary accumulation point \(|\Psi_\ast\rangle\in\Mb\) satisfying \(\Delta\hat G[\Psi_\ast]|\Psi_\ast\rangle=0\), i.e., an eigenstate of \(\hat G[\Psi_\ast]\). Conversely, when \(\mathcal G(\Psi)\) is nonsingular, every constrained stationary point obeys the same condition, matching the multiplier condition for pure-state constrained search at regular values~\cite{Wang2026}. This subsequence argument establishes neither full-trajectory convergence nor attainment of the global constrained minimum.
\subsection{Nonunitary and unitary representations of the constrained flow}
\label{subsec:integration-constrained-flow}
\label{subsec:unitary-representation-imaginary-time}

Dividing \([\tau_0,\tau]\) into \(n\) steps \(\Delta\tau=(\tau-\tau_0)/n\) with \(\tau_k=\tau_0+k\Delta\tau\) and piecewise-constant \(\Delta\hat G_k:=\Delta\hat G[\Psi(\tau_{k-1})]\) gives \(\hat V_n := e^{-\Delta\hat G_n\Delta\tau}\cdots e^{-\Delta\hat G_1\Delta\tau}\). If \(\Delta\hat G[\Psi(\tau)]\) is continuous on \([\tau_0,\tau]\), then \(|\Psi(\tau)\rangle = \lim_{n\to\infty}\hat V_n|\Psi_0\rangle = \hat V(\tau,\tau_0)|\Psi_0\rangle\), with time-ordered propagator
\begin{equation}
\hat V(\tau,\tau_0) := \mathcal T\exp\!\left[-\int_{\tau_0}^{\tau}\dd s\,\Delta\hat G[\Psi(s)]\right].
\label{eq:exact-nonunitary-propagator}
\end{equation}
Here, \(\mathcal T\) places operators at later imaginary times to the left, since generators at different times need not commute. The propagator is evaluated along the selected trajectory and generally depends on the initial state, with \(\Delta\hat G[\Psi(\tau)]\) evaluated on the current state and \(\hat V(\tau,\tau')|\Psi(\tau')\rangle=|\Psi(\tau)\rangle\) for \(\tau_0\le\tau'\le\tau\). Different admissible multiplier representatives differ by shifts in \(\ker\mathcal G(\Psi(\tau))\) at every time and preserve that trajectory, although they may change the propagator's action on other vectors. Since \(\langle\Delta\hat G\rangle_\Psi=0\), the state remains normalized. Along the same trajectory, \(\hat V(\tau,\tau_0)\) equals the uncentered propagator \(\mathcal T\exp\!\left[-\int_{\tau_0}^{\tau}\dd s\,\hat G[\Psi(s)]\right]\) divided by the norm of its action on \(|\Psi_0\rangle\), yielding the normalized evolution in \cref{eq:exact-constrained-imaginary-time}. Differentiating the pure-state density operator \(\hat\rho(\tau):=|\Psi(\tau)\rangle\langle\Psi(\tau)|=\hat V(\tau,\tau_0)\hat\rho_0\hat V^\dagger(\tau,\tau_0)\), where \(\hat\rho_0:=|\Psi_0\rangle\langle\Psi_0|\), via \cref{eq:exact-constrained-imaginary-time} yields
\begin{equation}
\frac{\dd}{\dd\tau}\hat\rho(\tau)
= -\{\Delta\hat G(\tau),\hat\rho(\tau)\}
= \bigl[[\hat\rho(\tau),\Delta\hat G(\tau)],\hat\rho(\tau)\bigr],
\label{eq:density-matrix-flow}
\end{equation}
where the double-commutator form relies on purity (\(\hat\rho^2=\hat\rho\)) and centering (\(\hat\rho\Delta\hat G\hat\rho=0\)), and thus generally does not apply for mixed states. 

For unconstrained imaginary-time evolution, the equation for the pure-state projector takes the form of a double-bracket flow~\cite{Gluza2026}, with a corresponding gradient flow on the unitary group~\cite{McMahon2026}. For the constrained trajectory the same construction applies with the instantaneous \(\hat G(\tau)\)~\cite{CuomoKrylov2026}. Although \(\hat V(\tau,\tau_0)\) is nonunitary, the same pure-state trajectory is generated unitarily by the Hermitian operator
\begin{equation}
\hat A(\tau) = -\ii\left[\Delta\hat G(\tau),\hat\rho(\tau)\right],
\label{eq:exact-hermitian-generator}
\end{equation}
which satisfies \(\hat A^\dagger(\tau)=\hat A(\tau)\) and \(\langle\hat A(\tau)\rangle_{\Psi}=0\). Since \(\hat\rho|\Psi\rangle=|\Psi\rangle\) and \(\langle\Delta\hat G\rangle_\Psi=0\), it also obeys \(\hat A(\tau)|\Psi(\tau)\rangle=-\ii\Delta\hat G(\tau)|\Psi(\tau)\rangle\) and therefore generates the state-vector evolution in \cref{eq:exact-constrained-imaginary-time}. The corresponding density-operator evolution is
\begin{equation}
\frac{\dd}{\dd\tau}\hat\rho(\tau) = -\ii\left[\hat A(\tau),\hat\rho(\tau)\right].
\label{eq:exact-generator-action}
\end{equation}

With this choice of generator, \(|\Psi(\tau)\rangle = \hat U_A(\tau,\tau_0)|\Psi_0\rangle = \hat V(\tau,\tau_0)|\Psi_0\rangle\) with
\begin{equation}
\hat U_A(\tau,\tau_0) := \mathcal T\exp\!\left[-\ii\int_{\tau_0}^{\tau}\dd s\,\hat A(s)\right],
\label{eq:exact-unitary-propagator}
\end{equation}
where \(\hat A(\tau)\) is evaluated along the selected exact trajectory (equality holds on \(|\Psi_0\rangle\), not as operators on \(\Hil\)). Any Hermitian shift \(\hat K(\tau)\) satisfying \(\hat K(\tau)|\Psi(\tau)\rangle=0\), such as \(\mu(\tau)[\Id-\hat\rho(\tau)]\) with \(\mu(\tau)\in\mathbb R\), leaves the state-vector derivative unchanged, while a scalar shift \(\hat A(\tau)\mapsto\hat A(\tau)+\alpha(\tau)\Id\) (\(\alpha(\tau)\in\mathbb R\)) changes only the global phase, leaving \(\hat\rho(\tau)\) and the projective trajectory invariant. CQITE therefore seeks, within an accessible Hermitian subspace, a generator whose action best approximates the exact constrained tangent in projective space.

\section{Projective approximation of constrained imaginary-time evolution}
\label{sec:projective-cqite}
\subsection{Bures trajectory error}
\label{subsec:error-decomposition-variational}

We approximate the propagated state \(\hat U_A(\tau,\tau_0)|\Psi_0\rangle\) by evolving with the Hermitian generator \(\App^\alpha:=\App+\alpha\Id\). Here \(\App\) belongs to \(\Aset:=\operatorname{span}_{\mathbb R}\{\hat P_I\}_{I=1}^{N}\), the real linear span of a Hermitian operator pool on \(\Hil\), and \(\alpha\in\mathbb R\). Starting from \(|\Psi_{\mathrm{app}}^\alpha(\tau_0)\rangle=|\Psi_0\rangle\), the shifted approximate ket obeys
\begin{equation}
\frac{\dd}{\dd\tau}|\Psi_{\mathrm{app}}^\alpha(\tau)\rangle
= -\ii\App^\alpha(\tau)|\Psi_{\mathrm{app}}^\alpha(\tau)\rangle,
\label{eq:app-state-flow}
\end{equation}
with propagator \(\hat U_{\mathrm{app}}^\alpha(\tau,\tau_0)\). We write \(|\Psi_{\mathrm{app}}\rangle:=|\Psi_{\mathrm{app}}^0\rangle\) and \(\hat U_{\mathrm{app}}:=\hat U_{\mathrm{app}}^0\) for the unshifted state and propagator. The scalar shift changes only the global phase: \(|\Psi_{\mathrm{app}}^\alpha(\tau)\rangle=\exp\!\left[-\ii\int_{\tau_0}^{\tau}\alpha(s)\,\dd s\right]|\Psi_{\mathrm{app}}(\tau)\rangle\). Duhamel's identity yields
\begin{equation}
\begin{aligned}
|\Psi(\tau)\rangle - |\Psi_{\mathrm{app}}^\alpha(\tau)\rangle
&= -\ii\int_{\tau_0}^{\tau}\hat U_{\mathrm{app}}^\alpha(\tau,s) \\
&\quad \times\bigl[\hat A(s)-\App^\alpha(s)\bigr]|\Psi(s)\rangle\,\dd s.
\end{aligned}
\label{eq:duhamel-projection}
\end{equation}
We can verify the above identity by applying the differential operator \(\left[\frac{\dd}{\dd\tau}+\ii\App^\alpha\right]\) from the left to both sides. Using the pure-state Bures distance \(D_{\mathrm B}(|\Phi\rangle,|\Psi\rangle):=\min_{\gamma\in\mathbb R}\||\Phi\rangle-e^{\ii\gamma}|\Psi\rangle\|\), the phase-independent projection error \(e_{\mathrm{proj}}(\tau):=D_{\mathrm B}(|\Psi(\tau)\rangle,\allowbreak |\Psi_{\mathrm{app}}(\tau)\rangle)\) equals \(\min_{\alpha}\||\Psi(\tau)\rangle-|\Psi_{\mathrm{app}}^\alpha(\tau)\rangle\|\) over continuous real functions \(\alpha\). Applying the triangle inequality and unitary invariance to \cref{eq:duhamel-projection} gives, for any continuous phase rate \(\alpha\),
\begin{equation}
e_{\mathrm{proj}}(\tau)\leq\int_{\tau_0}^{\tau}\left\|\left[\Delta\hat G(s)-\ii\App^\alpha(s)\right]|\Psi(s)\rangle\right\|\,\dd s.
\label{eq:projective-duhamel-generator}
\end{equation}
We require the residual norm to be independent of the relative phase between the exact and approximate states. We therefore impose \(\langle\App^\alpha\rangle_\Psi=0\), fixing \(\alpha_{\mathrm{*}}:=-\langle\App\rangle_\Psi\) and giving \(\App^{\alpha_{\mathrm{*}}}=\Delta\App\). Notice that, at fixed \(\App\), this choice also minimizes the integral upper bound in \cref{eq:projective-duhamel-generator}. If a continuous family \(\hat A_\star(\tau)\in\Aset\) of pointwise minimizers of the centered integrand exists along this path, it also minimizes the integral bound over \(\Aset\).

Related estimates based on integrated residuals appear in variational Schr\"odinger dynamics~\cite{Martinazzo2020,Lasser2022}. For variational imaginary-time evolution, Ref.~\cite{Zoufal2023} formulates a phase-independent Bures estimate using the residual along the variational trajectory. In \cref{eq:projective-duhamel-generator}, however, the residual is evaluated along the exact constrained trajectory. Direct evaluation of this bound therefore generally requires information about that reference solution beyond the propagated approximate states.
\subsection{Variational equations}
\label{subsec:projective-variational-equations}

At a fixed state, we suppress the time argument and vary \(\App\) and \(\alpha\) independently. Because \(\hat A(\tau)|\Psi(\tau)\rangle=-\ii\Delta\hat G(\tau)|\Psi(\tau)\rangle\),
\begin{equation}
\begin{aligned}
\mathcal E[\App,\alpha]
&:= \bigl\|(\Delta\hat G-\ii\App^\alpha)|\Psi\rangle\bigr\|^2 \\
&= \mathcal E[\App]+\bigl(\alpha+\langle\App\rangle_\Psi\bigr)^2,
\end{aligned}
\label{eq:phase-decomposition}
\end{equation}
where \(\mathcal E[\App]:=\mathcal E[\App,\alpha_{\mathrm{*}}]\) is the Bures residual, with \(\alpha_{\mathrm{*}}=-\langle\App\rangle_\Psi\). Comparing a McLachlan fit with the quantum natural gradient~\cite{Stokes2020,Chen2025} requires accounting for the phase component of the residual in \cref{eq:phase-decomposition}, since normalization forces only \(\operatorname{Re}\langle\Psi|\dot\Psi\rangle=0\) while leaving the imaginary part free. A minimizing pair \((\hat A_\star,\alpha_\star)\) exists because the vectors \(-\ii(\App+\alpha\Id)|\Psi\rangle\) span a finite-dimensional real linear subspace. Writing \(\gplus=\hat A_\star+\alpha_\star\Id\), we vary the generator and phase rate independently as \(\hat A_\star+\eta_1\hat X\) and \(\alpha_\star+\eta_2\), where \(\hat X\in\Aset\) is arbitrary and \(\eta_1,\eta_2\in\mathbb R\). Stationarity gives
\begin{equation}
\begin{aligned}
&\left.\frac{\partial}{\partial\eta_1}\mathcal E[\hat A_\star+\eta_1\hat X,\alpha_\star+\eta_2]\right|_{\eta_1=\eta_2=0} \\
&\quad = \langle\{\gplus,\hat X\}\rangle_\Psi -\ii\langle[\Delta\hat G,\hat X]\rangle_\Psi = 0,\\
&\left.\frac{\partial}{\partial\eta_2}\mathcal E[\hat A_\star+\eta_1\hat X,\alpha_\star+\eta_2]\right|_{\eta_1=\eta_2=0} \\
&\quad = 2\langle\gplus\rangle_\Psi = 0.
\end{aligned}
\label{eq:local-first-variation}
\end{equation}
The second condition in \cref{eq:local-first-variation} enforces \(\langle\gplus\rangle_\Psi=0\), i.e., \(\alpha_\star=-\langle\hat A_\star\rangle_\Psi\) and \(\gplus=\Delta\hat A_\star\). Substituting this into the first condition and using \([\Delta\hat G,\hat X]=[\hat G,\hat X]\) yields, at each imaginary time \(\tau\),
\begin{equation}
\langle\{\Delta\hat A_\star,\Delta\hat X\}\rangle_{\Psi}
= \ii\langle[\Delta\hat G,\hat X]\rangle_{\Psi},
\qquad \forall\,\hat X\in\Aset.
\label{eq:continuous-variational-equation}
\end{equation}
For arbitrary finite variations \(\hat X\in\Aset\) and \(\xi\in\mathbb R\), expanding \(\mathcal E[\hat A_\star+\hat X,\alpha_\star+\xi]\) around any stationary pair and using \cref{eq:local-first-variation} gives
\begin{equation}
\mathcal E[\hat A_\star+\hat X,\alpha_\star+\xi] - \mathcal E[\hat A_\star,\alpha_\star] = \bigl\|(\hat X+\xi\Id)|\Psi\rangle\bigr\|^2.
\label{eq:local-global-minimum}
\end{equation}
Thus every stationary pair is a global minimizer. Choosing \(\xi=-\langle\hat X\rangle_\Psi\) gives \(\mathcal E[\hat A_\star+\hat X,\alpha_\star+\xi] - \mathcal E[\hat A_\star,\alpha_\star] = \|\Delta\hat X|\Psi\rangle\|^2 \geq 0\). At the fixed state, directions of zero variance form the \emph{redundant subspace} \(\Aset_{\mathrm{red}}:=\{\hat X\in\Aset\mid\Delta\hat X|\Psi\rangle=0\}\); they leave the projected tangent and phase-minimized residual unchanged and include \(\Id\) whenever \(\Id\in\Aset\). We choose a complementary \emph{admissible subspace} \(\Aset_{\mathrm{adm}}\), so that \(\Aset=\Aset_{\mathrm{adm}}\oplus\Aset_{\mathrm{red}}\). Every variation then has a unique decomposition \(\hat X=\hat X_{\mathrm{adm}}+\hat X_{\mathrm{red}}\), and every nonzero admissible direction has strictly positive variance. For any such decomposition, choosing \(\xi=-\langle\hat X_{\mathrm{red}}\rangle_\Psi\) yields \((\hat X+\xi\Id)|\Psi\rangle=\hat X_{\mathrm{adm}}|\Psi\rangle\). The phase variable therefore absorbs redundant variations, so we may minimize independently over \(\App\in\Aset_{\mathrm{adm}}\) and \(\alpha\in\mathbb R\); if \(\Aset_{\mathrm{red}}\) contains a direction \(\hat X_{\mathrm{red}}\) with \(\langle\hat X_{\mathrm{red}}\rangle_\Psi\ne0\), the same minimum is attained by searching over the full space \(\Aset\) with \(\alpha=0\):
\begin{equation}
\min_{\substack{\App\in\Aset_{\mathrm{adm}}\\\alpha\in\mathbb R}}\mathcal E[\App,\alpha] = \min_{\App\in\Aset}\mathcal E[\App,0].
\label{eq:identity-enlarged-minimum}
\end{equation}

\subsection{Error reduction and energy descent}
\label{sec:adm}
\label{sec:energy}

At a fixed state \(|\Psi\rangle\), let \(\hat A_\star(\alpha)\in\Aset\) minimize \(\mathcal E[\App,\alpha]\) over the generator for an arbitrary fixed phase \(\alpha\), and let \((\hat A_\star,\alpha_\star)\) be a joint minimizer. We write \(\hat A_\star^\alpha:=\hat A_\star(\alpha)+\alpha\Id\), \(\mathcal E_\alpha:=\mathcal E[\hat A_\star(\alpha),\alpha]\), and \(\mathcal E_\star:=\mathcal E[\hat A_\star,\alpha_\star]\). We choose \(\hat A_\star(\alpha_\star)=\hat A_\star\). Define \(\delta\hat A(\alpha):=\hat A_\star-\hat A_\star(\alpha)\), \(\delta\alpha:=\alpha_\star-\alpha\), and \(\delta\hat A^\alpha:=\delta\hat A(\alpha)+\delta\alpha\Id\). At the fixed-phase minimum, the generator stationarity condition in \cref{eq:local-first-variation} holds for every test operator \(\hat X\in\Aset\):
\begin{equation}
\langle\{\hat A_\star^\alpha,\hat X\}\rangle_\Psi = \ii\langle[\Delta\hat G,\hat X]\rangle_\Psi,
\qquad \forall\,\hat X\in\Aset.
\label{eq:fixed-field-equation}
\end{equation}
To compare the two minima, we apply \cref{eq:local-global-minimum} with \(\hat X=-\delta\hat A(\alpha)\) and \(\xi=-\delta\alpha\), which take the joint minimizer to the fixed-phase pair. This gives
\begin{equation}
\mathcal E_\star - \mathcal E_\alpha = -\bigl\|\delta\hat A^\alpha|\Psi\rangle\bigr\|^2 \leq 0.
\label{eq:2}
\end{equation}
\Cref{eq:2} quantifies the reduction in the squared residual due to phase optimization. The minima coincide precisely when \(\delta\hat A(\alpha)|\Psi\rangle=-\delta\alpha|\Psi\rangle\), that is, when the generator difference is redundant with eigenvalue \(-\delta\alpha\) on the current state.
Since \(\hat A_\star^{\alpha_\star}=\Delta\hat A_\star\) is centered, subtracting \cref{eq:fixed-field-equation} from \cref{eq:continuous-variational-equation} gives
\begin{equation}
\langle\{\delta\hat A^\alpha,\hat X\}\rangle_\Psi=0,
\qquad \forall\,\hat X\in\Aset.
\label{eq:field-difference-orthogonality}
\end{equation}
If the operator pool contains \(\Id\), \cref{eq:identity-enlarged-minimum} ensures that the zero-phase fit over \(\Aset\) already attains the joint minimum, so the error reduction in \cref{eq:2} vanishes at \(\alpha=0\). This is the case for a complete Pauli basis on a QITE domain~\cite{Motta2020,Sun2021}. However, the identity is not always included in the operator pools used in the literature~\cite{Kamakari2022}.

We next compare the energy derivatives generated by the two fits at the same state. We assume that \(\hat H\) is time independent and that the fitted tangents preserve the constraints to first order in all comparisons below. Write \(E[\hat A]:=-\ii\langle[\hat H,\hat A]\rangle_\Psi\) for the energy derivative generated by \(\hat A\), and define \(E_\star:=E[\hat A_\star]\) and \(E_\alpha:=E[\hat A_\star(\alpha)]\). The constraint terms in \(\hat G\) therefore make no contribution, giving \(E_\star-E_\alpha=-\ii\langle[\Delta\hat G,\delta\hat A(\alpha)]\rangle_\Psi\). The joint field equation at \(\hat X=\delta\hat A(\alpha)\), with \(\hat A_\star^{\alpha_\star}=\hat A_\star+\alpha_\star\Id\), gives
\begin{equation}
\begin{aligned}
E_\star-E_\alpha
&=-\bigl\langle\{\hat A_\star^{\alpha_\star},\delta\hat A(\alpha)\}\bigr\rangle_\Psi\\
&=-\bigl\langle\{\hat A_\star^{\alpha_\star},\delta\hat A^\alpha\}\bigr\rangle_\Psi=-2\alpha_\star\langle\delta\hat A^\alpha\rangle_\Psi.
\end{aligned}
\label{eq:energy-derivative-anticommutator}
\end{equation}
To obtain the second equality, substitute \(\delta\hat A(\alpha)=\delta\hat A^\alpha-\delta\alpha\Id\), so that \(\langle\{\hat A_\star^{\alpha_\star},\delta\hat A(\alpha)\}\rangle_\Psi=\langle\{\hat A_\star^{\alpha_\star},\delta\hat A^\alpha\}\rangle_\Psi-2\delta\alpha\langle\hat A_\star^{\alpha_\star}\rangle_\Psi\). The scalar term vanishes by the joint phase condition \(\langle\hat A_\star^{\alpha_\star}\rangle_\Psi=0\). For the last equality, expanding the joint generator gives \(-\langle\{\hat A_\star^{\alpha_\star},\delta\hat A^\alpha\}\rangle_\Psi=-\langle\{\hat A_\star,\delta\hat A^\alpha\}\rangle_\Psi-2\alpha_\star\langle\delta\hat A^\alpha\rangle_\Psi\). The first term vanishes on setting \(\hat X=\hat A_\star\) in \cref{eq:field-difference-orthogonality}.
Applying \cref{eq:field-difference-orthogonality} again, now with \(\hat X=-\delta\hat A(\alpha)\), yields \(\|\delta\hat A^\alpha|\Psi\rangle\|^2=\delta\alpha\langle\delta\hat A^\alpha\rangle_\Psi\).
The norm identity above rewrites \cref{eq:2} as \(\mathcal E_\star-\mathcal E_\alpha=-\delta\alpha\langle\delta\hat A^\alpha\rangle_\Psi\). Eliminating the common expectation value using \cref{eq:energy-derivative-anticommutator} gives, for \(\delta\alpha\ne0\),
\begin{equation}
E_\star-E_\alpha
=\frac{2\alpha_\star}{\delta\alpha}(\mathcal E_\star-\mathcal E_\alpha).
\label{eq:energy-derivative-difference}
\end{equation}
The factor \(2\alpha_\star/\delta\alpha\) can be positive, negative, or zero, so a smaller residual does not in general imply a more negative energy derivative. If \(\delta\alpha=0\), the norm identity forces both differences to vanish.
At \(\alpha=0\), write \(E_{\alpha=0}:=E[\gzero]\). For \(\alpha_\star\ne0\), \cref{eq:energy-derivative-difference} gives \(E_\star-E_{\alpha=0}=2(\mathcal E_\star-\mathcal E_0)\); the same identity holds when \(\alpha_\star=0\), because both differences then vanish.
The exact constrained flow has energy derivative \(E_{\rm ex}:=-2\langle(\Delta\hat G)^2\rangle_\Psi\), as in \cref{eq:constrained-energy-descent}. Expanding \cref{eq:phase-decomposition} at \(\alpha=0\) and applying \cref{eq:fixed-field-equation} with \(\hat X=\gzero\) gives \(E_{\alpha=0}=E_{\rm ex}+2\mathcal E_0\); the preceding relation then yields \(E_\star=E_{\rm ex}+2\mathcal E_\star\). Since \(0\leq\mathcal E_\star\leq\mathcal E_0\leq\mathcal E[0,0]=\langle(\Delta\hat G)^2\rangle_\Psi\), we obtain
\begin{equation}
E_{\rm ex} \leq E_\star \leq E_{\alpha=0} \leq 0.
\label{eq:energy-hierarchy}
\end{equation}
\Cref{eq:local-first-variation,eq:local-global-minimum} imply that the middle inequality is strict precisely when \(\langle\gzero\rangle_\Psi\neq 0\).
\Cref{eq:energy-hierarchy} compares derivatives at the same state; along separately propagated trajectories, they can cross (Appendix~\ref{subsec:spin-z}).
\section{Finite-step and quantum implementation of CQITE}
\label{sec:cqite-implementation}
\subsection{Quantum implementation}
\label{subsec:quantum-implementation}
\label{sec:CQITE-algorithm}

To obtain measurable coordinates in the pool \(\{\hat P_I\}_{I=1}^{N}\), expand \(\App(\tau)=\sum_{I=1}^{N}a_I(\tau)\hat P_I\) with real coefficients \(\mathbf a(\tau)=(a_1(\tau),\ldots,a_N(\tau))^{\mathsf T}\). Setting \(\hat X=\hat P_I\) in \cref{eq:continuous-variational-equation} gives the real symmetric linear system
\begin{equation}
\begin{aligned}
2\sum_{J=1}^{N}M_{IJ}(\tau)\,a_J(\tau) &= b_I(\tau), \qquad I=1,\ldots,N,\\
M_{IJ}(\tau) &:= \tfrac12\langle\{\Delta\hat P_I,\Delta\hat P_J\}\rangle_{\Psi},\\
b_I(\tau) &:= -2\operatorname{Im}\langle\hat G(\tau)\hat P_I\rangle_{\Psi}.
\end{aligned}
\label{eq:LinearSystemVector}
\end{equation}

At a fixed state, \cref{eq:LinearSystemVector} coincides with the phase-corrected imaginary-time equation of Ref.~\cite{Zoufal2023} for tangent vectors \(-\ii\hat P_I|\Psi\rangle\) and instantaneous generator \(\hat G\): eliminating the phase rate replaces the matrix of second moments by the covariance matrix \(M\) while leaving the right-hand side unchanged~\cite{Tuysuz2026}, and the two matrices agree whenever every pool operator has zero expectation, such as purely imaginary Hermitian generators acting on a real state~\cite{Gomes2021}.

Here \(\mathbf b(\tau)=(b_1(\tau),\ldots,b_N(\tau))^{\mathsf T}\) is distinct from the constraint targets \(\bm b\). For any \(\mathbf x\in\mathbb R^N\) and \(\hat P_{\mathbf x}=\sum_I x_I\hat P_I\), \(\mathbf x^{\mathsf T}M(\tau)\mathbf x = \|\Delta\hat P_{\mathbf x}(\tau)|\Psi(\tau)\rangle\|^2 \geq 0\). By the same null-space argument as in \cref{subsec:exact-constrained-flow}, \(\mathbf b(\tau)\in\operatorname{Ran}M(\tau)\), so \cref{eq:LinearSystemVector} is always consistent even when \(M(\tau)\) is singular. Choosing the Moore--Penrose solution and evaluating \cref{eq:phase-decomposition} at the joint minimum with \(f_0(\tau):=\langle[\Delta\hat G(\tau)]^2\rangle_{\Psi}\) gives
\begin{equation}
\begin{aligned}
\mathbf a_\star(\tau) &= \frac12 M(\tau)^+\mathbf b(\tau),\\
\mathcal E_\star(\tau) &= f_0(\tau) - \frac12\mathbf b(\tau)^{\mathsf T}\mathbf a_\star(\tau),
\end{aligned}
\label{eq:cqite-pseudoinverse-solution}
\end{equation}

with \(\hat A_\star(\tau)=\sum_I a_{\star,I}(\tau)\hat P_I\) and instantaneous projection residual \(\varepsilon_{\rm proj}(\tau):=\sqrt{\mathcal E_\star(\tau)}\).

\begin{figure}[tbp]
\refstepcounter{algorithm}\label{alg:CQITE}%
\hrule height 0.8pt\vspace{3pt}%
\noindent{\small\textbf{Algorithm~\thealgorithm.} Constrained quantum imaginary-time evolution (CQITE)}\par
\vspace{3pt}\hrule height 0.4pt\vspace{3pt}%
\begin{minipage}{\columnwidth}
\footnotesize\raggedright
\begin{algorithmic}[1]
\Require \(|\Phi_0\rangle=|\Psi_0\rangle\in\Mb\), \(\hat H\), \(\{\hat B_i\}_{i=1}^m\) with targets \(\bm b\), \(\Delta\tau\), \(N_{\mathrm{step}}\), Hermitian pool \(\{\hat P_I\}_{I=1}^N\), product formula, and constraint enforcement.
\Ensure \(|\Phi_{N_{\mathrm{step}}}\rangle\), \(\{E_n\}_{n=0}^{N_{\mathrm{step}}}\), and \(\{\varepsilon_{\rm proj}^{(n)}\}_{n=1}^{N_{\mathrm{step}}}\).
\State Estimate \(E_0 = \langle\hat H\rangle_{\Phi_0}\).
\For{\(n=1,\ldots,N_{\mathrm{step}}\)}
    \State Measure \(\mathcal G_{ij}^{(n)}\) and \(\gamma_i^{(n)}\) on \(|\Phi_{n-1}\rangle\) using the definitions following \cref{eq:constraint-multiplier-system}.
    \State Solve \(\bm\beta^{(n)}=(\mathcal G^{(n)})^+\bm\gamma^{(n)}\); form \(\hat G_n=\hat H+\sum_{i=1}^m\beta_i^{(n)}\hat B_i\) and \(\Delta\hat G_n=\hat G_n-\langle\hat G_n\rangle_{\Phi_{n-1}}\Id\).
    \State Measure \(M_{IJ}^{(n)}\) and \(b_I^{(n)}\) on \(|\Phi_{n-1}\rangle\) via \cref{eq:LinearSystemVector}.
    \State Solve \(\mathbf a_\star^{(n)}=\frac12(M^{(n)})^+\mathbf b^{(n)}\) and set \(\hat A_n^\star=\sum_{I=1}^N a_{\star,I}^{(n)}\hat P_I\).
    \State Evaluate \(f_0^{(n)}=\langle(\Delta\hat G_n)^2\rangle_{\Phi_{n-1}}\) and \((\varepsilon_{\rm proj}^{(n)})^2=f_0^{(n)}-\frac12(\mathbf b^{(n)})^{\mathsf T}\mathbf a_\star^{(n)}\) [\cref{eq:cqite-pseudoinverse-solution}].
    \State Apply \(\hat S_{\mathrm{TS},n}\approx e^{-\ii\hat A_n^\star\Delta\tau}\) and enforce \(\langle\Phi_n|\hat B_i|\Phi_n\rangle=b_i\) (\(i=1,\ldots,m\)) via \(|\Phi_n\rangle=\hat C_n\hat S_{\mathrm{TS},n}|\Phi_{n-1}\rangle\).
    \State Estimate \(E_n=\langle\hat H\rangle_{\Phi_n}\).
\EndFor
\State \Return \(|\Phi_{N_{\mathrm{step}}}\rangle\), \(\{E_n\}_{n=0}^{N_{\mathrm{step}}}\), and \(\{\varepsilon_{\rm proj}^{(n)}\}_{n=1}^{N_{\mathrm{step}}}\).
\end{algorithmic}
\end{minipage}
\vspace{3pt}\hrule height 0.8pt
\end{figure}

\Cref{alg:CQITE} summarizes the hybrid procedure on the grid \(\tau_n=\tau_0+n\Delta\tau\) of \cref{subsec:integration-constrained-flow}. At step \(n\), the equations above are evaluated on the current state \(|\Phi_{n-1}\rangle\) to determine \(\hat A_n^\star\) and the projection residual. The trial circuit \(\hat S_{\mathrm{TS},n}\approx e^{-\ii\hat A_n^\star\Delta\tau}\) is followed, when needed, by a unitary constraint-restoration step \(\hat C_n\), giving \(|\Phi_n\rangle=\hat C_n\hat S_{\mathrm{TS},n}|\Phi_{n-1}\rangle\), with \(\hat C_n=\Id\) when no correction is needed. We check the constraints on the trial state and after each correction, assuming a feasible restoration update exists for the chosen pool and incoming state (see \cref{subsec:h4-fixed-pools} for our molecular implementation). \Cref{subsec:finite-step-circuit} analyzes the errors of the completed step.

\subsection{Finite-step and circuit implementation}
\label{subsec:finite-step-circuit}

On the time grid \(\tau_k=\tau_0+k\Delta\tau\) (\(k=0,\ldots,n\)) of \cref{subsec:integration-constrained-flow}, we approximate \(\hat A(\tau)\) on each subinterval \([\tau_{k-1},\tau_k)\) by a constant \(\hat A_{\mathrm{app},k}\in\Aset\), writing \(\hat U_A^n:=\hat U_A(\tau_n,\tau_0)\) and \(\hat U_{\mathrm{app}}^n:=\hat U_{\mathrm{app}}(\tau_n,\tau_0)\). Let \(\hat S_{\mathrm{TS},k}\) be a Suzuki--Trotter approximation to \(e^{-\ii\hat A_{\mathrm{app},k}\Delta\tau}\) and \(\hat S_{\mathrm{TS}}^n:=\hat S_{\mathrm{TS},n}\cdots\hat S_{\mathrm{TS},1}\). Applying the Bures triangle inequality to \(e_{\mathrm{tot}}(\tau_n):=D_{\mathrm B}(\hat U_A^n|\Psi_0\rangle,\hat S_{\mathrm{TS}}^n|\Psi_0\rangle)\) separates the projection error \(D_{\mathrm B}(\hat U_A^n|\Psi_0\rangle,\hat U_{\mathrm{app}}^n|\Psi_0\rangle)\) from the product-formula error \(D_{\mathrm B}(\hat U_{\mathrm{app}}^n|\Psi_0\rangle,\hat S_{\mathrm{TS}}^n|\Psi_0\rangle)\). Applying Duhamel's identity subinterval by subinterval cancels all intermediate boundary terms, so the phase-minimized form of \cref{eq:projective-duhamel-generator} holds for piecewise-constant \(\App\). With \(R(\tau):=\bigl\|[\Delta\hat G(\tau)-\ii\Delta\App(\tau)]|\Psi(\tau)\rangle\bigr\|\) assumed \(C^2\) on each step (using its right-hand limit at \(\tau_{k-1}\)), integrating its Taylor expansion with a uniform remainder gives
\begin{equation}
\begin{aligned}
e_{\mathrm{tot}}(\tau_n)
&\leq \sum_{k=1}^{n}\bigl[\Delta\tau\,R(\tau_{k-1})+\tfrac12 R'(\tau_{k-1})\Delta\tau^2 \\
&\quad + \mathcal O(\Delta\tau^3)\bigr]
  + D_{\mathrm B}\bigl(\hat U_{\mathrm{app}}^{n}|\Psi_0\rangle,\hat S_{\mathrm{TS}}^{n}|\Psi_0\rangle\bigr).
\end{aligned}
\label{eq:finite-step-total-bures-bound}
\end{equation}

For fixed total time \(\tau_n-\tau_0\) and uniform derivative and product-formula bounds, \cref{eq:finite-step-total-bures-bound} separates the leading projection term, the piecewise-constant derivative error [\(\mathcal O(\Delta\tau)\) overall], and the Suzuki--Trotter error [\(\mathcal O((\Delta\tau)^2)\) overall for a second-order product formula~\cite{Childs2021}]. Here \(R(\tau)\) is evaluated on the exact reference state for a given generator sequence; in an actual run, the generator is fitted on the current approximate state, so the measured residual serves as a local error indicator rather than a direct substitute for \(R(\tau_{k-1})\) without an additional state-error bound.

To see why a constraint correction may be needed, let \(T\) be the subspace of directions orthogonal to \(|\Psi\rangle\) that preserve the expectations to first order, and let \(V\) be the accessible subspace orthogonal to \(|\Psi\rangle\) spanned by \(-\ii\Delta\hat P_I|\Psi\rangle\). Writing \(P_T\) and \(P_V\) for the orthogonal projectors under the real inner product and setting \(h=-\Delta\hat H|\Psi\rangle\), CQITE produces \(P_V P_T h\), whereas imposing the linearized constraints inside \(V\) yields \(P_{V\cap T}h\)~\cite{Hackl2020}. Both agree whenever \(P_V P_T h\in T\), since \(h-P_T h\) and \(P_T h-P_V P_T h\) are orthogonal to \(V\cap T\).

In general, the second projection can introduce a normal component that shifts the \(j\)-th expectation under the trial step by \(-\ii\Delta\tau\langle[\hat B_j,\hat A_k^\star]\rangle_{\Phi_{k-1}} + \mathcal O((\Delta\tau)^2)\). Unless each factor automatically preserves a symmetry sector fixing the constraints, we follow \(\hat S_{\mathrm{TS},k}\) with a unitary restoration step \(\hat C_k\) (\(\hat C_k=\Id\) when none is needed), setting \(\hat W_k=\hat C_k\hat S_{\mathrm{TS},k}\) and \(|\Phi_k\rangle=\hat W_k|\Phi_{k-1}\rangle\) from \(|\Phi_0\rangle=|\Psi_0\rangle\). Comparing states step by step via unitary invariance and the triangle inequality yields
\begin{equation}
\begin{aligned}
D_{\mathrm B}(|\Psi(\tau_n)\rangle,|\Phi_n\rangle)
&\leq e_{\mathrm{tot}}(\tau_n) \\
&\quad + \sum_{k=1}^{n}D_{\mathrm B}\bigl(\hat S_{\mathrm{TS},k}|\Phi_{k-1}\rangle,|\Phi_k\rangle\bigr),
\end{aligned}
\label{eq:corrected-step-bound}
\end{equation}

where \(e_{\mathrm{tot}}(\tau_n)\) is the uncorrected error bounded in \cref{eq:finite-step-total-bures-bound} for the same generator sequence. When the trial tangent violates a constraint at first order, the correction can be \(\mathcal O(\Delta\tau)\) per step, so the product-formula order alone does not determine the order of the completed step.
\section{Phase optimization in the two-spin XXZ model}
\label{sec:spin-application}

Consider two XXZ spins with vanishing local fields, transverse coupling \(J>0\), and longitudinal coupling \(J_z\geq 0\). In the zero-magnetization sector \(\Hil_0\) with basis \(|0\rangle=|\uparrow\downarrow\rangle\), \(|1\rangle=|\downarrow\uparrow\rangle\) and Pauli operators \(\tx,\ty,\tz\), the restricted Hamiltonian is \(\hat H_0=-J_z\Id+J\tx\), with ground state \(|g\rangle=(|0\rangle-|1\rangle)/\sqrt2\) and energy \(E_g=-J_z-J\). Every generator considered here preserves \(\Hil_0\).

Take \(\App=a_x\tx+a_y\ty\) and write \(\rv=(x,y,z)\) for the pure-state Bloch vector. Fixing \(\alpha=0\) yields \(a_x=0\) and \(a_y=-Jz\), so the ordinary fit conserves \(y=\langle\ty\rangle_\Psi\) even though \(\tx\) is available in the pool. For \(z\neq 0\), joint minimization instead yields
\begin{equation}
a_{x,\star}=-\frac{Jxy}{z},\quad
a_{y,\star}=-J\!\left(z+\frac{y^2}{z}\right),\quad
\alpha_\star=\frac{Jy}{z},
\label{eq:spin-main-fields}
\end{equation}

which reproduces the exact state-vector derivative (Appendix~\ref{subsec:spin-xy}) and gives \(\dot y=-2a_{x,\star}z=2Jxy\). Centering the previously fitted ordinary generator would leave \(y\) constant.

From the initial Bloch vector \(\rv_0=(0,m,R)\) with \(0<m<1\) and \(R=\sqrt{1-m^2}\), the ordinary (\(\alpha=0\), subscript \(\mathrm{ord}\)) and joint (\(\star\)) trajectories approach different limits as \(\tau\to\infty\):
\begin{equation}
\rno(\tau)\to (-R,m,0),\qquad
\rv_\star(\tau)\to (-1,0,0).
\label{eq:spin-limits}
\end{equation}

\begin{figure*}[tb]
 \centering
 \renewcommand{\spinheight}{3.05cm}
 \input{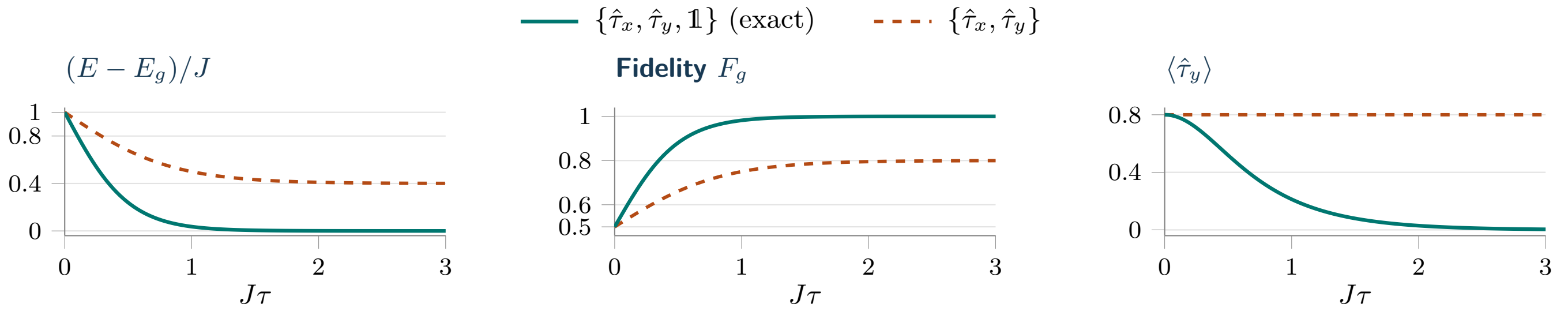}
 \caption{Two-spin evolution from \(\rv_0=(0,4/5,3/5)\). With the phase rate fixed to zero, the energy remains at least \(2J/5\) above \(E_g\) and the fidelity tends to \(4/5\). Joint optimization reproduces the exact imaginary-time trajectory; the identity in the legend denotes the independent phase variation.}
 \label{fig:spinlimits}
\end{figure*}

Along \(\rv_\star(\tau)\), \(z=R\sech(2J\tau)>0\) for all finite \(\tau\), so the ground-state fidelity \(F_g=(1-x)/2\) tends to unity, whereas the ordinary fit stalls at \((1+R)/2\) (\cref{fig:spinlimits}).

The qualitative effect depends on the pool: for the single operator \(\tz\), both fits preserve \(z\) and differ only in speed along the same orbit (Appendix~\ref{subsec:spin-z}), with further cases analyzed in Appendix~\ref{subsec:spin-alternatives}.
\section{Numerical benchmark: Linear \texorpdfstring{$\mathrm{H}_4$}{H4} chain}
\label{sec:applications}

Hydrogen chains are standard test systems for electronic-structure methods as correlation grows with bond length~\cite{Sinitskiy2010,Marie2021,Bertels2022}, alongside distortions of \(\mathrm H_4\) toward square geometries~\cite{Zheng2023}. We study the equally spaced linear \(\mathrm H_4\) chain at spacing \(R=1.5\text{ \AA}\) in the STO--3G basis, matching the geometry of Ref.~\cite{Gomes2021}. We fix three orbital occupations at their exact ground-state values in this basis and construct a correlated initial state satisfying them. We compare fixed singles (S) and singles-plus-doubles (S+D) pools (including spin flips) in the full 70-determinant four-electron space \(\Hil_{N=4}\).

Unlike the restricted spin pools of \cref{sec:spin-application}, the full S and S+D pools contain all spin-orbital number operators and thus already include the identity on \(\Hil_{N=4}\): \(\frac14\sum_{p,\sigma}c_{p\sigma}^\dagger c_{p\sigma}=\hat N/4=\Id\). By \cref{sec:adm}, optimizing the global phase leaves the local minimum and fitted state-vector derivative unchanged. We can therefore examine how adding two-body generators affects the states reachable at fixed orbital occupations.
\subsection{Electronic model and ground-state reference}
\label{subsec:h4-system}

With four clamped hydrogen nuclei at spacing \(R=1.5\text{ \AA}\) (\(1\text{ \AA}=1.8897261254578281\,a_0\), where \(a_0\) is the Bohr radius), we work in atomic units (\(E_h\)) and report electronic energies excluding nuclear repulsion. In four orthonormal spatial orbitals \(\phi_p\) (\(p=1,\ldots,4\)) and spin projections \(\sigma\in\{\uparrow,\downarrow\}\), the fermionic operators \(c_{p\sigma}^\dagger,c_{p\sigma}\) define the electronic Hamiltonian
\begin{equation}
\hat H = \sum_{pq\sigma}h_{pq}c_{p\sigma}^\dagger c_{q\sigma}
       + \frac12\sum_{pqrs\sigma\sigma'}v_{pq;rs}
         c_{p\sigma}^\dagger c_{q\sigma'}^\dagger c_{s\sigma'}c_{r\sigma},
\label{eq:h4-hamiltonian}
\end{equation}

where \(h_{pq}\) contains kinetic energy and electron--nucleus attraction, \(v_{pq;rs}=\iint\phi_p^*(\mathbf x)\phi_r(\mathbf x)\allowbreak\phi_q^*(\mathbf x')\phi_s(\mathbf x')|\mathbf x-\mathbf x'|^{-1}\dd^3x\,\dd^3x'\) are unantisymmetrized Coulomb integrals with \((p,q)\) created and \((r,s)\) annihilated, and the spin-resolved electron numbers \(\hat N_\sigma=\sum_{p=1}^4 c_{p\sigma}^\dagger c_{p\sigma}\) satisfy \([\hat H,\hat N_\sigma]=0\).

The spatial orbitals \(\phi_p(\mathbf r)=\sum_{A=1}^4 B_{Ap}\chi_A(\mathbf r)\) come from closed-shell restricted Hartree--Fock (RHF) in the hydrogen STO--3G basis~\cite{Hehre1969}, with exponents \((\alpha_1,\alpha_2,\alpha_3)=(3.42525091,\allowbreak 0.62391373,\allowbreak 0.16885540)\,a_0^{-2}\) and contractions \((d_1,d_2,d_3)=(0.15432897,\allowbreak 0.53532814,\allowbreak 0.44463454)\), ordered by increasing RHF energy and held fixed, with orbital signs \((\operatorname{sgn}B_{1p})_{p=1}^{4}=\allowbreak(-,+,+,-)\).

In the sector \(\Hil_{2,2}\) with zero spin projection (\(N_\uparrow=N_\downarrow=2\)), the Slater determinants \(|D_{pq;rs}\rangle=c_{p\uparrow}^\dagger c_{q\uparrow}^\dagger c_{r\downarrow}^\dagger c_{s\downarrow}^\dagger|\mathrm{vac}\rangle\) (\(p<q\), \(r<s\)) form an orthonormal basis of dimension \(\binom42^2=36\). Full configuration interaction (FCI) diagonalization in \(\Hil_{2,2}\) (and equivalently in the 70-dimensional space \(\Hil_{N=4}\)) yields the nondegenerate ground energy \(E_0=-3.524884489458\,E_h\), excitation gap \(0.070592\,E_h\), and spin-summed RHF orbital occupations \(n_p^{(0)}:=\sum_\sigma\langle\Psi_{\rm gs}|c_{p\sigma}^\dagger c_{p\sigma}|\Psi_{\rm gs}\rangle\) equal to \((n_1^{(0)},n_2^{(0)},n_3^{(0)},n_4^{(0)})\simeq(1.822085,\allowbreak 1.654506,\allowbreak 0.351315,\allowbreak 0.172094)\).
\subsection{Operator pools, initialization, and occupation enforcement}
\label{subsec:h4-fixed-pools}

We impose three independent constraints in \cref{alg:CQITE}, \(\hat B_i = \hat n_i := \sum_{\sigma}c_{i\sigma}^\dagger c_{i\sigma}\) with \(\langle\hat n_i\rangle_\Psi = b_i = n_i^{(0)}\) (\(i=1,2,3\)) at full FCI precision; \(\sum_{p=1}^4\hat n_p=4\Id\) on \(\Hil_{N=4}\) fixes \(\langle\hat n_4\rangle=n_4^{(0)}\) automatically, though all four occupations are monitored at every step.

Following Eq.~(20) and Sec.~III of Ref.~\cite{Penz2025}, we build \(|\Psi_{\rm init}\rangle\in\Mb\) in the common eigenbasis of \(\{\hat n_i\}\), where \(\hat n_i|D_{pq;rs}\rangle=\Lambda_{pq;rs,i}|D_{pq;rs}\rangle\) with \(\Lambda_{pq;rs,i}=\delta_{ip}+\delta_{iq}+\delta_{ir}+\delta_{is}\). Linear feasibility (\(\lambda_{pq;rs}\geq 0\), \(\sum\lambda_{pq;rs}=1\), \(\sum\Lambda_{pq;rs,i}\lambda_{pq;rs}=n_i^{(0)}\)) sets admissible weights \(\lambda_{pq;rs}=|C_{pq;rs}^{\rm init}|^2\) while leaving relative phases free. We choose the complex four-determinant state
\begin{equation}
\begin{aligned}
|\Psi_{\rm init}\rangle
&= \sqrt{\lambda_{12;12}}|D_{12;12}\rangle
 + e^{\ii 7\pi/20}\sqrt{\lambda_{12;13}}|D_{12;13}\rangle \\
&\quad + \sqrt{\lambda_{14;14}}|D_{14;14}\rangle
 + \sqrt{\lambda_{23;24}}|D_{23;24}\rangle,
\end{aligned}
\label{eq:h4-feasible-initial-state}
\end{equation}

with relative phases \((0,7\pi/20,0,0)\) and uniquely determined weights
\begin{equation}
\begin{aligned}
\lambda_{12;12} &= \tfrac14\bigl(n_1^{(0)}+2n_2^{(0)}-2n_3^{(0)}-2\bigr) \simeq 0.60711672,\\
\lambda_{12;13} &= \tfrac12\bigl(n_1^{(0)}+2n_3^{(0)}-2\bigr) \simeq 0.26235760,\\
\lambda_{14;14} &= \tfrac14\bigl(6-n_1^{(0)}-2n_2^{(0)}-2n_3^{(0)}\bigr) \simeq 0.04156837,\\
\lambda_{23;24} &= 1-\tfrac12 n_1^{(0)} \simeq 0.08895730,
\end{aligned}
\label{eq:h4-initial-weights}
\end{equation}

and all remaining weights in \(\Hil_{N=4}\) set to zero, giving initial electronic energy \(-3.162332535639\,E_h\).

Generalized single and double excitations have been used in fermionic QITE~\cite{Tsuchimochi2023}; here we retain both Hermitian quadratures of every off-diagonal monomial together with all diagonal operators. With independent spins \(\sigma,\sigma',\eta,\eta'\in\{\uparrow,\downarrow\}\) (allowing spin flips) and spin-orbital ordering \((1\uparrow,\ldots,4\uparrow,1\downarrow,\ldots,4\downarrow)\) (\(c_p=c_{p\uparrow}\), \(c_{p+4}=c_{p\downarrow}\)),
\begin{equation}
\begin{aligned}
\hat A_{\rm S} &= \sum_{p,q=1}^{4}\sum_{\sigma,\sigma'}a_{p\sigma;q\sigma'}c_{p\sigma}^\dagger c_{q\sigma'},\\
\hat A_{\rm D} &= \sum_{\substack{p\sigma<q\sigma'\\r\eta<s\eta'}}\chi_{p\sigma,q\sigma';r\eta,s\eta'}
                  c_{p\sigma}^\dagger c_{q\sigma'}^\dagger c_{s\eta'}c_{r\eta},
\end{aligned}
\label{eq:h4-generator-spaces}
\end{equation}

with \(\hat A_{\rm SD}=\hat A_{\rm S}+\hat A_{\rm D}\), Hermiticity \(a_{p\sigma;q\sigma'}=a_{q\sigma';p\sigma}^*\), \(\chi_{p\sigma,q\sigma';r\eta,s\eta'}=\chi_{r\eta,s\eta';p\sigma,q\sigma'}^*\), and no occupied--virtual, spin, or disjoint-index restrictions.

Both pools are evolved from \cref{eq:h4-feasible-initial-state} via \cref{alg:CQITE} with \(\Delta\tau=0.02\,E_h^{-1}\) and \(N_{\rm step}=10\,000\) (\(\tau_{\rm f}=200\,E_h^{-1}\)) in double precision using NumPy~\cite{Harris2020} and SciPy~\cite{Virtanen2020}. Including each diagonal once and taking \(T+T^\dagger\) followed by \(\ii(T-T^\dagger)\) for every off-diagonal monomial \(T\) (eight singles diagonals first, then distinct spin-orbital pairs lexicographically; for doubles, the upper triangle of the lexicographic pair matrix row by row) yields 64 singles and \(64+28^2=848\) S+D operators before removing linear dependencies. We solve the least-squares fit via SVD of the stacked real and imaginary centered tangent columns with singular-value cutoff \(\max(10^{-12},10^{-10}s_{\max})\). For states in \(\Hil_{2,2}\), spin-changing terms map into orthogonal sectors and take zero minimum-norm weight, so both trajectories remain in \(\Hil_{2,2}\).

\emph{Enforcement of the occupations.}---Linearized expectation corrections are also used in constrained Hartree--Fock--Bogoliubov minimization~\cite{Robledo2011}. We apply the fitted rotations in a symmetric second-order product (half angles forward, then reversed, merging the central step) to obtain a trial state \(|\phi\rangle\). Whenever \(\max_{i\leq 3}|d_i|>2\times 10^{-14}\) (\(d_i:=\langle\hat n_i\rangle_\phi - b_i\)), we recompute the centered tangent matrix for the same pool at \(|\phi\rangle\). In its truncated real SVD \(U_r\Sigma_r V_r^{\mathsf T}\), the columns of \(U_r\) recombine into a basis \(\{u_\ell\}\) orthonormal for the real inner product. The linearized occupation change under \(\sum_\ell q_\ell u_\ell\) is \(L\mathbf q\), with \(L_{i\ell} = 2\operatorname{Re}\inner{\hat n_i\phi}{u_\ell}\) (\(i=1,2,3\)). Using a relative singular-value cutoff of \(10^{-12}\) for both covariance and response solves, we take \(\mathbf q=-L^+\mathbf d\), compute the rotation angles \(V_r\Sigma_r^{-1}\mathbf q\), apply the rotations symmetrically (halving angles if needed to reduce \(\max_i|d_i|\)), and iterate until \(\max_{i\leq 3}|d_i|\leq 2\times 10^{-14}\). This loop converged without subdividing \(\Delta\tau\) in both runs; its success depends on the linearized occupation response of the pool, and \cref{eq:energy-hierarchy} gives no monotonicity guarantee for the corrected finite step.
\subsection{Convergence and one-particle spectrum barrier}
\label{subsec:h4-numerical-comparison}

\begin{figure}[t]
    \centering
    \includegraphics[width=\columnwidth]{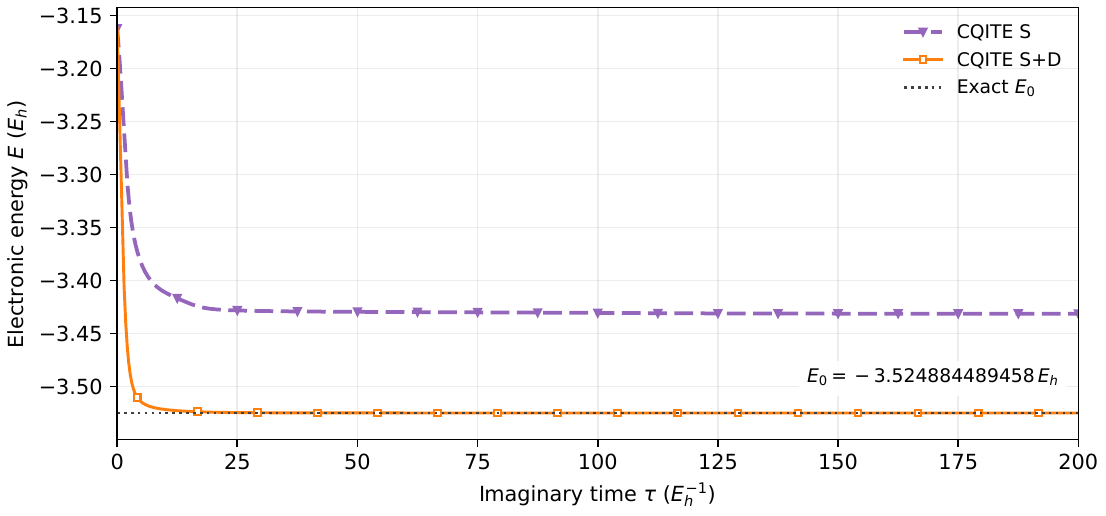}
    \caption{Occupation-constrained CQITE for linear \(\mathrm H_4\)/STO--3G at \(R=1.5\text{ \AA}\). Both runs start from \cref{eq:h4-feasible-initial-state} and enforce three independent orbital occupations. CQITE-S (dashed) levels off above the exact ground-state energy \(E_0\), whereas CQITE-S+D (solid) converges to the FCI reference line.}
    \label{fig:h4-benchmark-panels}
\end{figure}

\Cref{fig:h4-benchmark-panels} compares the two energy trajectories. At \(\tau_{\rm f}=200\,E_h^{-1}\), the CQITE-S energy has nearly leveled off at \(-3.431252555393\,E_h\) (\(93.631934\,\mathrm{m}E_h\) above \(E_0\)), whereas CQITE-S+D reaches \(E_0=-3.524884489458\,E_h\) within \(10^{-12}\,E_h\).

Every singles rotation, including those restoring the occupations, acts by unitary conjugation on the full one-particle density matrix \(\gamma_{\mu\nu}=\langle c_\mu^\dagger c_\nu\rangle\) and therefore preserves its eigenvalues~\cite{Gigena2020}, whereas the prescribed spin-summed orbital occupations do not determine these eigenvalues uniquely. Specifically, the smallest eigenvalue of \(\gamma\) is \(0.025003\) in \(|\Psi_{\rm init}\rangle\) versus \(0.086041\) in the nondegenerate ground state. Because one-body unitaries cannot alter this spectrum, CQITE-S cannot reach \(E_0\) even with spin flips and exact ground-state occupations enforced. Adding doubles breaks this orbital-rotation invariant and recovers the FCI ground energy.

Before correction, maximum occupation deviations reached \(8.95\times 10^{-4}\) (S) and \(2.76\times 10^{-5}\) (S+D); after correction, \(\max_{n,p}|n_p(\tau_n)-n_p^{(0)}|<2.1\times 10^{-14}\) across all 10\,000 steps in both runs.

To test the effect of phase optimization at fixed occupations, we retain only the 24 spin-preserving off-diagonal singles (Appendix~\ref{app:h4-phase}). Both fits use the complex initial state in \cref{eq:h4-feasible-initial-state} and the same occupation correction. At \(\tau=5\,E_h^{-1}\), the joint fit gives an energy \(6.19\,\mathrm{m}E_h\) below the zero-phase result. The ordering reverses near \(\tau=29.5\,E_h^{-1}\).

\section{Conclusions}
\label{sec:conclusions}

We have formulated a projective variational principle for approximating constrained imaginary-time evolution with a fixed pool of Hermitian generators. Optimizing the global phase rate jointly with the generator coefficients removes the generator's expectation value at the current state and yields a positive-semidefinite covariance system that defines a unique projected tangent even when the coefficients are nonunique.

For a restricted pool, joint phase optimization reduces the squared local error relative to the zero-phase fit by the squared distance between the two minimizing state-vector derivatives; when both tangents preserve the constraints to first order at the same state, their instantaneous energy-descent rates differ by twice this gain. In the two-spin XXZ model, joint optimization can speed up evolution along a fixed orbit or lift an artificial conservation law imposed by the zero-phase fit to reach a different limiting state, whereas centering the generator after fitting leaves the physical path unchanged.

For linear \(\mathrm H_4\), the full S and S+D pools already contain the identity on \(\Hil_{N=4}\). Singles rotations conserve the spectrum of the one-particle density matrix and plateau above the ground state, while adding doubles removes this barrier and recovers the reference energy at the prescribed orbital occupations.

Bounding the total trajectory error of constrained CQITE solely from local residuals and constraint corrections measured along the propagated states remains an open question.

\begin{acknowledgments}
MS acknowledges support by the IRA Programme, project
no.~FENG.02.01-IP.05-0006/23, financed by the FENG program 2021--2027,
Priority FENG.02, Measure FENG.02.01, with the support of the FNP. LCB acknowledges support
from the Polish National Science Centre (NCN) through
the Sonata Bis (grant no. UMO-2024/54/E/ST2/00316).

{\rightskip=0pt plus 1fil\relax
Code and data for all simulations are available at \mbox{\url{https://github.com/studzinskimg-afk/cqite}}.\par}
\end{acknowledgments}

\section*{AI Use Disclosure}
We used Codex and Astra~6.3 to help develop the code for the numerical simulations reported in this paper.

\appendix
\section{Two-spin XXZ model}
\label{app:two-spin-xxz}

We analyze an analytically solvable two-spin XXZ model whose zero-magnetization sector \(\Hil_0\) is an effective two-level system. Because the evolution remains inside an exact eigenspace of the conserved magnetization, the constraint holds identically throughout. For any (possibly mixed) normalized density operator \(\hat\rho\) supported in \(\Hil_0\), normalized imaginary-time evolution obeys \(\dot{\hat\rho}=-\{\Delta\hat H_0,\hat\rho\}\) with \(\Delta\hat H_0=\hat H_0-\operatorname{Tr}(\hat\rho\hat H_0)\Id\), so cyclicity of the trace gives \(\frac{\dd}{\dd\tau}\operatorname{Tr}(\hat\rho\hat H_0)=-2\operatorname{Tr}[\hat\rho(\Delta\hat H_0)^2]\).
\subsection{Exact solution and generator}
\label{subsec:two-spin-exact-solution}

With time-independent longitudinal coupling \(J_z\), transverse coupling \(J_\perp>0\), and local fields \(h_1,h_2\), the Hamiltonian is
\begin{equation}
\hat H = h_1\hat\sigma_1^z + h_2\hat\sigma_2^z + J_z\hat\sigma_1^z\hat\sigma_2^z
       + J_\perp\!\left(\hat\sigma_1^+\hat\sigma_2^- + \hat\sigma_1^-\hat\sigma_2^+\right),
\label{eq:two-spin-Hamiltonian}
\end{equation}

where \(\hat\sigma_i^\pm=(\hat\sigma_i^x\pm\ii\hat\sigma_i^y)/2\). Since \(\hat H\) commutes with \(\hat M_z:=\hat\sigma_1^z+\hat\sigma_2^z\), it decomposes over \(\Hil=\Hil_{-2}\oplus\Hil_0\oplus\Hil_2\); the polarized sectors \(|\downarrow\downarrow\rangle\) and \(|\uparrow\uparrow\rangle\) have energies \(E_{\mp 2}=\mp(h_1+h_2)+J_z\). In the ordered basis \(\{|0\rangle=|\uparrow\downarrow\rangle,|1\rangle=|\downarrow\uparrow\rangle\}\) of \(\Hil_0\) with Pauli vector \(\btau=(\tx,\ty,\tz)\), the sector Hamiltonian is \(\hat H_0=-J_z\Id+\mathbf h\cdot\btau\), where \(\mathbf h=(J_\perp,0,\delta)\), \(\delta:=h_1-h_2\), \(|\mathbf h|=\sqrt{\delta^2+J_\perp^2}\), and \(\hat{\mathbf h}:=\mathbf h/|\mathbf h|\), with eigenvalues \(E_{0,\pm}=-J_z\pm|\mathbf h|\).

For an initial state \(\hat\rho_0\) supported in \(\Hil_0\), \(\hat\rho(\tau)=\hat V_0(\tau)\hat\rho_0\hat V_0^\dagger(\tau)\) with \(\hat V_0(\tau):=e^{-\tau\hat H_0}/\sqrt{Z_0(\tau)}\) and \(Z_0(\tau):=\operatorname{Tr}[\hat\rho_0 e^{-2\tau\hat H_0}]\). Writing \(\hat\rho(\tau)=\frac12[\Id+\rv(\tau)\cdot\btau]\), with \(\rv_0:=\rv(0)\), \(s_0:=\hat{\mathbf h}\cdot\rv_0\), and \(\rv_{0,\perp}:=\rv_0-s_0\hat{\mathbf h}\), the exact Bloch trajectory is
\begin{equation}
\rv(\tau)
= \frac{\rv_{0,\perp}\sech(2|\mathbf h|\tau) + [s_0-\tanh(2|\mathbf h|\tau)]\hat{\mathbf h}}
       {1-s_0\tanh(2|\mathbf h|\tau)},
\label{eq:two-spin-bloch-vector-evolution}
\end{equation}

with energy \(E_{\mathrm{CITE}}(\tau)=\operatorname{Tr}[\hat\rho(\tau)\hat H_0]=-J_z+\mathbf h\cdot\rv(\tau)\). For \(s_0<1\), \(\rv(\tau)\to -\hat{\mathbf h}\) and \(E_{\mathrm{CITE}}(\tau)\to E_{0,-}\) as \(\tau\to\infty\), while \(s_0=1\) is the stationary excited eigenstate (\(E_{0,+}\)). For any \(\hat\rho_0\) supported in \(\Hil_0\), the energy descent identity evaluates to \(\frac{\dd}{\dd\tau}\langle\hat H_0\rangle_{\hat\rho} = -2\langle(\Delta\hat H_0)^2\rangle_{\hat\rho} = -2[|\mathbf h|^2-(\mathbf h\cdot\rv(\tau))^2]\leq 0\), vanishing only at the eigenstates \(\rv=\pm\hat{\mathbf h}\).

Restricting to pure states (\(|\rv_0|=1\)), the canonical Hermitian generator \(\hat A(\tau)=-\ii[\hat H_0,\hat\rho(\tau)]\) follows from \([\mathbf u\cdot\btau,\mathbf v\cdot\btau]=2\ii(\mathbf u\times\mathbf v)\cdot\btau\) and \cref{eq:two-spin-bloch-vector-evolution}:
\begin{equation}
\begin{aligned}
\hat A(\tau) &= \bigl[\mathbf h\times\tilde\rv(\tau)\bigr]\cdot\btau,
\qquad \tilde\rv(\tau):=\frac{\rv_0}{D(\tau)},\\
D(\tau) &:= \cosh(2|\mathbf h|\tau)-s_0\sinh(2|\mathbf h|\tau),
\end{aligned}
\label{eq:two-spin-exact-A-bloch}
\end{equation}

since \(\mathbf h\times\tilde\rv(\tau)=\mathbf h\times\rv(\tau)\). At eigenstates \(\rv_0=\pm\hat{\mathbf h}\), \(\hat A(\tau)\equiv 0\); for any \(s_0<1\), \(D(\tau)\) grows exponentially and \(\lim_{\tau\to\infty}\hat A(\tau)=0\).
\subsection{Local minimization in the zero-magnetization sector}
\label{subsec:spin-reduction}

Write \(J=J_\perp\), \(\omega=|\mathbf h|\), and \(\rv=(x,y,z)\) with \(|\rv|=1\). On \(\Hil_0\), the sector Paulis are restrictions of \(\tx=\hat T+\hat T^\dagger\), \(\ty=-\ii(\hat T-\hat T^\dagger)\), and \(\tz=\tfrac12(\hat\sigma_1^z-\hat\sigma_2^z)\) with \(\hat T=\hat\sigma_1^+\hat\sigma_2^-\); all commute with \(\hat M_z\), so every pool below preserves the constraint even under finite unitary steps. At a pure state, \(\hat A=\vel\cdot\btau\) with \(\vel = \mathbf h\times\rv = (-\delta y,\,\delta x-Jz,\,Jy)\) and \(\langle(\Delta\hat H_0)^2\rangle_\Psi = |\vel|^2 = \omega^2-(Jx+\delta z)^2\). The full traceless pool \(\{\tx,\ty,\tz\}\) contains \(\hat A\) and achieves zero local error; the effect of \(\Id\) arises for restricted pools.

\begin{figure*}[t]
 \centering
 \renewcommand{\spinheight}{3.0cm}
 \input{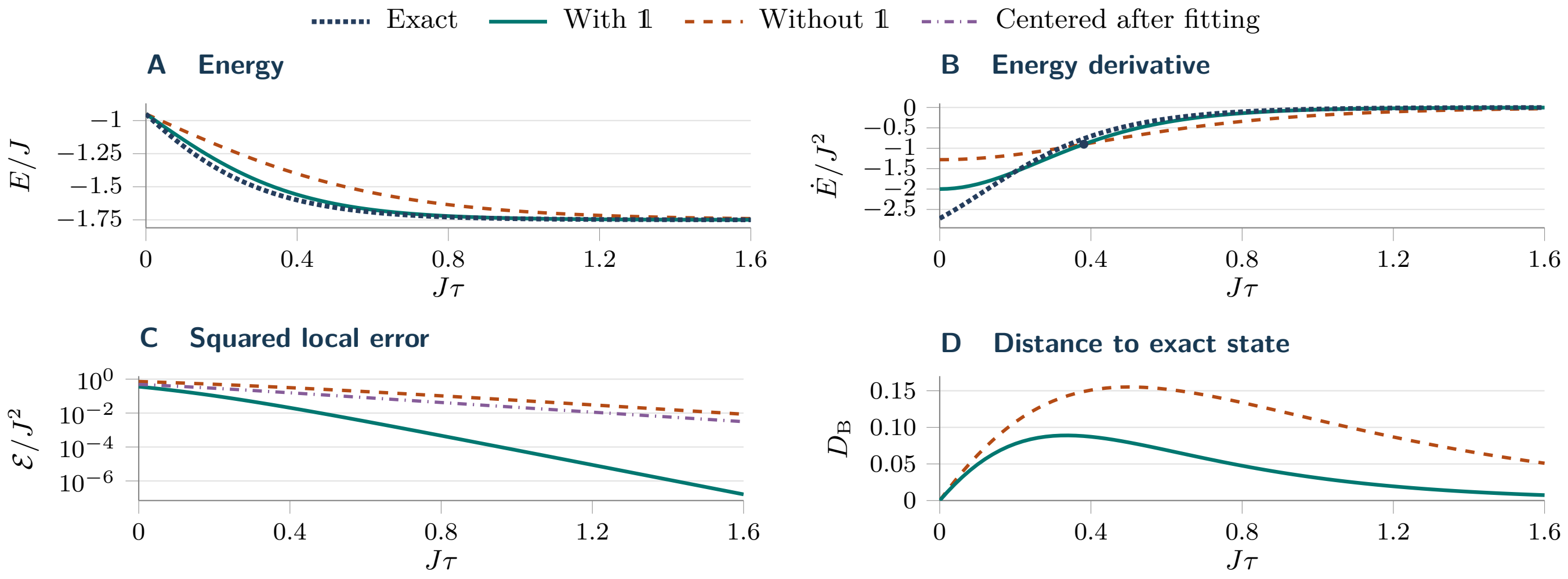}
 \caption{Separate trajectories for \(\{\tz\}\) vs.\ \(\{\tz,\Id\}\) with \(m=3/5\), \(R=4/5\), \(J_z=J/2\), and \(h_1=-h_2=-3J/8\) (initial ket \((2|0\rangle+\ii|1\rangle)/\sqrt5\), \(E_g=-7J/4\)). The approximate rates cross at \(J\tau\simeq 0.3814\); panel C uses a logarithmic scale. The centered-after-fitting curve is evaluated on the ordinary trajectory; the exact squared residual is zero.}
 \label{fig:spinpaths}
\end{figure*}

For \(\App=\gv\cdot\btau\) in a real span of traceless operators and \(\App^\alpha=\App+\alpha\Id\), using \(\hat A\ketp=-\ii\Delta\hat H_0\ketp\), \((\rv\cdot\btau)\ketp=\ketp\), and \((\mathbf u\cdot\btau)^2=|\mathbf u|^2\Id\) gives
\begin{equation}
\begin{aligned}
\eloss[\App,\alpha]
&= \|(\hat A-\App-\alpha\Id)\ketp\|^2 \\
&= |\vel-\gv-\alpha\rv|^2 \\
&= |\vel-\gv|^2 + 2\alpha\,\gv\cdot\rv + \alpha^2.
\end{aligned}
\label{eq:spin-loss}
\end{equation}

At fixed \(\gv\), minimizing over \(\alpha\) gives \(\alpha=-\gv\cdot\rv\) and \(\min_\alpha\eloss[\App,\alpha]=|\vel-\gv|^2-(\gv\cdot\rv)^2=|(\vel-\gv)\times\rv|^2=\tfrac14|\dot\rv_{\mathrm{ex}}-\dot\rv|^2\), the coefficient of \((\dd\tau)^2\) in the squared Bures distance between pure qubit evolutions from the same point (using \(\dot\rv=2\gv\times\rv\)).

For a Pauli-axis pool indexed by \(S\subseteq\{x,y,z\}\) (\(a_k=0\) for \(k\notin S\)), stationarity requires \(a_k+\alpha r_k = v_k\) (\(k\in S\)) and, with \(\Id\), \(\alpha+\sum_{k\in S}a_k r_k = 0\). Without \(\Id\) (\(\alpha=0\)), \(a_k=v_k\) (\(k\in S\)). With \(\Id\), eliminating \(a_k\) gives \((1-\sum_{k\in S}r_k^2)\alpha_\star=-\sum_{k\in S}v_k r_k\). If \(1-\sum_{k\in S}r_k^2=0\), then \(\rv\cdot\btau\) already lies in the pool and acts as \(\Id\) on \(\ketp\), so \(\eord=\eloss_\star\); otherwise, completing the square in \(\sum_{k\notin S}(v_k-\alpha r_k)^2\) yields
\begin{equation}
\eord - \eloss_\star = \frac{\bigl(\sum_{k\in S}v_k r_k\bigr)^2}{1-\sum_{k\in S}r_k^2},
\label{eq:spin-axis-gain}
\end{equation}

strictly positive whenever the traceless ordinary generator has nonzero expectation. With \(\dot\rv=2\gv\times\rv\) and \(\dot E=\mathbf h\cdot\dot\rv=-2\gv\cdot\vel\), stationarity at either minimum gives \(\eloss=|\vel|^2-\gv\cdot\vel\), so at a common state \(\dot E_{\mathrm{ord}}-\dot E_\star=2(\eord-\eloss_\star)\geq 0\).

As a single-state illustration, take \(\delta=0\), \(\ketp=|0\rangle\), and \(\hat P=\tz-\ty\); then \(\hat A=-J\ty\) and \(\eloss[a\hat P,\alpha]=(J-a)^2+(a+\alpha)^2\). Without \(\Id\), \(a=J/2\), \(\eord=J^2/2\), and \(\dot E_{\mathrm{ord}}=-J^2\); with \(\Id\), \(a_\star=J\), \(\alpha_\star=-J\), \(\eloss_\star=0\), and \(\dot E_\star=-2J^2\), because \((J\hat P-J\Id)|0\rangle=-J\ty|0\rangle\). An exact trajectory requires this match to persist along the evolution.
\subsection{One generator changes the speed along a fixed orbit}
\label{subsec:spin-z}

For \(\mathcal P=\{\tz\}\) vs.\ \(\{\tz,\Id\}\), \cref{eq:spin-loss} yields \(\eloss[a\tz,\alpha]=|\vel|^2+(1-z^2)a^2-2Jya+(\alpha+az)^2\). Stationarity gives \(a+\alpha z=Jy\) (and \(\alpha+az=0\) with \(\Id\)); for \(|z|<1\),
\begin{equation}
\begin{aligned}
\gzero &= Jy\,\tz, \qquad \alpha_\star = -\frac{Jyz}{1-z^2},\\
\gplus &= \frac{Jy}{1-z^2}(\tz-z\Id).
\end{aligned}
\label{eq:zfits}
\end{equation}

At arbitrary prescribed \(\alpha\), \(\min_a\eloss[a\tz,\alpha]=\eloss_\star+(1-z^2)(\alpha-\alpha_\star)^2\) and \(\dot E(\alpha)=-2Jy(Jy-\alpha z)\). At \(\alpha=0\) vs.\ \(\alpha_\star\), the minimum errors are \(|\vel|^2-J^2y^2\) vs.\ \(|\vel|^2-J^2y^2/(1-z^2)\), and the energy derivatives are \(-2J^2y^2\) vs.\ \(-2J^2y^2/(1-z^2)\), giving
\begin{equation}
\eord - \eloss_\star
= \frac{\dot E_{\mathrm{ord}}-\dot E_\star}{2}
= \frac{J^2y^2z^2}{1-z^2},
\label{eq:zgain}
\end{equation}

strictly positive for \(yz\neq 0\). At the poles \(|z|=1\), \(\tz\) acts as a scalar, both errors equal \(J^2\), and both rates vanish.

\emph{Separate trajectories.}---Choose \(0<m<1\), \(R=\sqrt{1-m^2}\), and \(|\Psi_0\rangle=\sqrt{(1+m)/2}|0\rangle+\ii\sqrt{(1-m)/2}|1\rangle\) with \(\rv_0=(0,R,m)\). Since \(\dot x=-2ay\), \(\dot y=2ax\), \(\dot z=0\), both flows stay on the circle \(\rv(v)=(-R\tanh v,\allowbreak R\sech v,\allowbreak m)\) with \(v(0)=0\) and \(\dot v=2a\cosh v\). Substituting \cref{eq:zfits} gives
\begin{equation}
v_{\mathrm{ord}} = 2JR\tau,\quad
v_\star = \frac{2J\tau}{R},\quad
\rv_\star(\tau) = \rno(\tau/R^2),
\label{eq:zpath}
\end{equation}

with energies \(E_j(\tau)=-J_z+\delta m-JR\tanh v_j\to -J_z+\delta m-JR\) (\(j\in\{\mathrm{ord},\star\}\)). Hence \(E_\star(\tau)<\Eord(\tau)\) for all finite \(\tau>0\), so joint optimization reaches any intermediate energy in a fraction \(R^2\) of the imaginary time while both share the same limit, with remaining gap \(E_j(\infty)-E_{0,-}=\omega-JR+\delta m\geq 0\) (vanishing if and only if \((J,\delta)=\omega(R,-m)\)).

\begin{figure*}[t]
 \centering
 \renewcommand{\spinheight}{3.0cm}
 \input{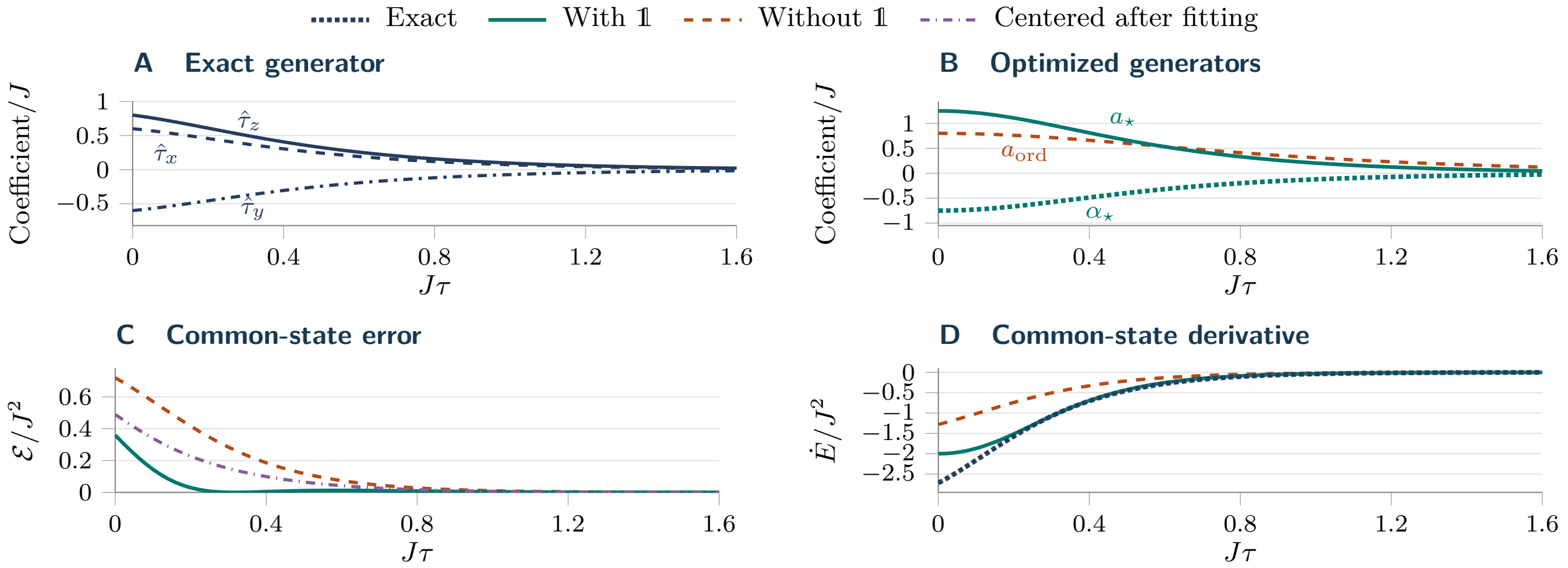}
 \caption{Generator coefficients and common-state comparisons for the parameters of \cref{fig:spinpaths}. Panels A and B show generator coefficients along each trajectory (dotted teal: identity coefficient). Panels C and D evaluate both minimizations at the shared input \(\rex(\tau)\), where \cref{eq:energy-hierarchy} holds throughout.}
 \label{fig:spingens}
\end{figure*}

\emph{Orbit containing the sector ground state.}---For \(\delta=-Jm/R\), the orbit contains \((-R,0,m)=-\hat{\mathbf h}\), with \(\omega=J/R\) and \(E_g=E_{0,-}=-J_z-J/R\). This state is the unique full-system ground state if and only if \(|h_1+h_2|<2J_z+\omega\). With \(u=v_\star\), \(D=\cosh u+\allowbreak m^2\sinh u\), and \(L=\sinh u+\allowbreak m^2(\cosh u-1)\), \cref{eq:two-spin-bloch-vector-evolution} yields
\begin{equation}
\begin{aligned}
\rex &= \frac{1}{D}\bigl(-RL,\,R,\,m(1+L)\bigr),\\
E_{\mathrm{CITE}}-E_g &= JR\,\frac{1-\tanh u}{1+m^2\tanh u},
\end{aligned}
\label{eq:spin-z-exact}
\end{equation}

whereas \(E_j-E_g=JR(1-\tanh v_j)\), so \(E_{\mathrm{CITE}}<E_\star<\Eord\) for all finite \(\tau>0\) and all three converge to the ground state in the zero-magnetization sector (\cref{fig:spinpaths}). Along their own trajectories, \(\dot E_\star=-2J^2\sech^2 v_\star\) and \(\dot E_{\mathrm{ord}}=-2J^2R^2\sech^2 v_{\mathrm{ord}}\) cross once because \(\cosh v_{\mathrm{ord}}/\cosh v_\star\) decreases strictly from \(1\) to \(0\) and passes through \(R\) (at \(J\tau\simeq 0.3814\) in \cref{fig:spinpaths}). Since \(D_{\mathrm B}^2=2-\sqrt{2+2\rex\cdot\rv(v)}\) and \(\partial_v(\rex\cdot\rv(v)) = R^2\sech^2 v\,(L-\sinh v)/D > 0\) for all \(v_{\mathrm{ord}}\leq v\leq v_\star\) (as \(L>\sinh v_\star\)), the jointly optimized state is also closer to \(\rex(\tau)\) in Bures distance at every finite \(\tau>0\).

\emph{Adding \(\Id\) vs.\ centering after fitting.}---For \(\delta=-Jm/R\), \cref{eq:two-spin-exact-A-bloch,eq:zfits,eq:zpath} give the trajectory generators
\begin{equation}
\begin{aligned}
\hat A(\tau) &= \frac{J}{D}\bigl(m\tx-m\ty+R\tz\bigr),\\
\hat A_{\mathrm{ord}}(\tau) &= JR\sech v_{\mathrm{ord}}\,\tz,\\
\gplus(\tau) &= \frac{J}{R}\sech v_\star\,(\tz-m\Id).
\end{aligned}
\label{eq:spin-z-generators}
\end{equation}

Keeping \(a_{\mathrm{ord}}=Jy\) at a common state (\(|z|<1\)) and minimizing only over \(\alpha\) gives \(Jy(\tz-z\Id)\), whose residual exceeds \(\eloss_\star\) by \(\min_\alpha\eloss[Jy\,\tz,\alpha] - \eloss_\star = (1-z^2)[Jy-Jy/(1-z^2)]^2 = J^2y^2z^4/(1-z^2)\) (at the poles both velocities vanish and the errors coincide). Centering an already fitted generator leaves its Bloch velocity unchanged; only joint reoptimization changes \(\dot\rv\) when \(yz\neq 0\). On the two trajectories of \cref{fig:spinpaths} with \(T_j=\tanh v_j\), \(\eord=2J^2m^2(1-T_{\mathrm{ord}})\) and \(\eloss_\star=J^2m^2(1-T_\star)^2\). For the parameters of \cref{fig:spingens} at \(\tau=0\), \(a_{\mathrm{ord}}=0.8J\) vs.\ \(a_\star=1.25J,\ \alpha_\star=-0.75J\); the squared residual drops from \(0.72J^2\) to \(0.4896J^2\) by centering alone and to \(0.36J^2\) by joint minimization, while \(\dot E\) changes from \(-1.28J^2\) to \(-2J^2\) only upon reoptimization.
\subsection{Two generators can change the limiting state}
\label{subsec:spin-xy}

We now derive the results of \cref{sec:spin-application} for \(\mathcal P=\{\tx,\ty\}\) vs.\ \(\{\tx,\ty,\Id\}\) at \(h_1=h_2=0\), \(J>0\), \(J_z\geq 0\). Since the polarized sectors have energy \(J_z\), \(|g\rangle=(|0\rangle-|1\rangle)/\sqrt2\) (\(E_g=-J_z-J\)) is the unique ground state of the full two-spin Hamiltonian. At any pure state in \(\Hil_0\), \(E=-J_z+Jx\), \(F_g=(1-x)/2\), and \(\hat A=J(-z\ty+y\tz)\), which includes the missing operator \(\tz\) whenever \(y\neq 0\). For \(\App=a_x\tx+a_y\ty\), \cref{eq:spin-loss} gives
\begin{equation}
\begin{aligned}
\eloss[\App,\alpha]
&= (a_x+\alpha x)^2 + (a_y+Jz+\alpha y)^2 \\
&\quad + (Jy-\alpha z)^2.
\end{aligned}
\label{eq:xy-loss}
\end{equation}

Setting \(\alpha=0\) yields \(\gzero=-Jz\ty\) (\(a_x=0\)), \(\eord=J^2y^2\), and \(\dot E_{\mathrm{ord}}=-2J^2z^2\). With \(\Id\) included, the normal equations are
\begin{equation}
\begin{pmatrix}1&0&x\\0&1&y\\x&y&1\end{pmatrix}
\begin{pmatrix}a_x\\a_y\\\alpha\end{pmatrix}
= \begin{pmatrix}0\\-Jz\\0\end{pmatrix},
\label{eq:spin-xy-system}
\end{equation}

with determinant \(1-x^2-y^2=z^2\). At prescribed \(\alpha\), the optimal generator cancels the first two squares in \cref{eq:xy-loss}, leaving \((Jy-\alpha z)^2\). For \(z\neq 0\), this vanishes at \cref{eq:spin-main-fields}, and the completed generator satisfies
\begin{equation}
\gplus - \hat A
= \frac{Jy}{z}(\Id-\rv\cdot\btau)
= \frac{2Jy}{z}(\Id-\hat\rho),
\label{eq:xy-null}
\end{equation}

which annihilates \(\ketp\). Hence \(\eloss_\star=0\), \(\dot E_\star=-2J^2(y^2+z^2)\), \(\dot E_{\mathrm{ord}}-\dot E_\star=2J^2y^2\), and \(\dot y=-2a_{x,\star}z=2Jxy\), so \(y>0\) decreases once \(x<0\). At \(z=0\), \(x\tx+y\ty\) already acts as \(\Id\) on \(\ketp\); both minima equal \(J^2y^2\) and both physical velocities vanish.

From \(\rv_0=(0,m,R)\) (\(0<m<1\), \(R=\sqrt{1-m^2}\), initial fidelity \(1/2\)), the two evolutions behave as follows.

\emph{Without \(\Id\).}---Here \((\dot x,\dot y,\dot z)=(-2Jz^2,0,2Jxz)\), so \(y=m\) is conserved and \(z^2=R^2-x^2\). Integrating \(\dot x=-2J(R^2-x^2)\) yields
\begin{equation}
\rno(\tau) = \bigl(-R\tanh(2JR\tau),\,m,\,R\sech(2JR\tau)\bigr),
\label{eq:xy-original}
\end{equation}

which terminates at \((-R,m,0)\), where the exact tangent still has squared norm \(J^2m^2>0\).

\emph{With \(\Id\).}---\Cref{eq:two-spin-bloch-vector-evolution} with \(s_0=0\) gives
\begin{equation}
\begin{aligned}
\rv_\star(\tau) &= \rex(\tau) \\
&= (-\tanh 2J\tau,\,m\sech 2J\tau,\,R\sech 2J\tau),
\end{aligned}
\label{eq:xy-exact}
\end{equation}

for which \(z=R\sech(2J\tau)>0\) at all finite \(\tau\), so \cref{eq:xy-null} holds throughout. The ratio \(y/z=m/R\) stays constant and the generator remains bounded,
\begin{equation}
\gplus(\tau) = \frac{J}{R}\bigl[m\Id + m\tanh(2J\tau)\tx - \sech(2J\tau)\ty\bigr],
\label{eq:spin-xy-bounded-generator}
\end{equation}

approaching \((Jm/R)(\Id+\tx)\), which annihilates \(|g\rangle\).

\begin{table}[tb]
\caption{Comparison of the \(\{\tx,\ty\}\) and \(\{\tx,\ty,\Id\}\) trajectories from \(\rv_0=(0,m,R)\) at \(h_1=h_2=0\).}
\label{tab:spin-xy-results}
\begin{ruledtabular}
\begin{tabular}{lcc}
Quantity & \(\{\tx,\ty\}\) & \(\{\tx,\ty,\Id\}\) \\
\colrule
\(E(\tau)-E_g\) & \(J[1-R\tanh(2JR\tau)]\) & \(J[1-\tanh(2J\tau)]\) \\
\(\dot E(\tau)\) & \(-2J^2R^2\sech^2(2JR\tau)\) & \(-2J^2\sech^2(2J\tau)\) \\
\(\eloss(\tau)\) & \(J^2m^2\) & \(0\) \\
\(\lim_{\tau\to\infty}F_g(\tau)\) & \((1+R)/2<1\) & \(1\)
\end{tabular}
\end{ruledtabular}
\end{table}

Using \(E-E_g=J(1+x)=2J(1-F_g)\), Table~\ref{tab:spin-xy-results} compares both evolutions; conserving \(y=m\) is an artifact of ordinary minimization setting \(a_x=0\) despite \(\tx\in\mathcal P\).
\subsection{Dependence on the choice of operators}
\label{subsec:spin-alternatives}

Both effects occur for the \emph{same} Hamiltonian (\(h_1=h_2=0\), \(J_z\geq 0\)) and \(\rv_0=(0,1,-1)/\sqrt2\), where \(\rex(\tau)=(-\tanh 2J\tau,\allowbreak\sech 2J\tau/\sqrt2,\allowbreak -\sech 2J\tau/\sqrt2)\) and \(\hat A=J(-z\ty+y\tz)\).

\emph{Pools \(\{\ty\}\) and \(\{\ty,\Id\}\).}---Stationarity gives \(a_{\mathrm{ord}}=-Jz\), \(a_\star=-Jz/(1-y^2)\), and \(\alpha_\star=-ya_\star\). Both preserve \(y=1/\sqrt2\); with \(\dot x=2az\) and \(z^2=1/2-x^2\), \(\rv_j=(-\tanh u_j,\,1,\,-\sech u_j)/\sqrt2\), with \(u_{\mathrm{ord}}=\sqrt2 J\tau\), \(u_\star=2\sqrt2 J\tau\), \(\eord=\tfrac12 J^2\), and \(\eloss_\star=\tfrac12 J^2\tanh^2 u_\star\). Although \(\sqrt2 J\ty-J\Id\) is exact at \(\tau=0\), both flows fix \(y\) and approach \(-J_z-J/\sqrt2>E_g\), with joint optimization halving the time to any intermediate energy.

\emph{Pools \(\{\tx,\tz\}\) and \(\{\tx,\tz,\Id\}\).}---Ordinary minimization gives \(\hat A_{\mathrm{ord}}=Jy\tz\), fixing \(z=-1/\sqrt2\) and yielding \(\rno=(-\tanh\sqrt2 J\tau,\allowbreak\sech\sqrt2 J\tau,\allowbreak -1)/\sqrt2\) with \(\eord=J^2/2\) and limiting fidelity \((1+1/\sqrt2)/2\). With \(\Id\), \((-Jz-\alpha y)^2\) vanishes for \(\alpha_\star=-Jz/y\), \(a_{x,\star}=-\alpha_\star x\), \(a_{z,\star}=Jy-\alpha_\star z\); along \(\rex\) (\(y>0\), \(z=-y\) for all finite \(\tau\)), \(\rv_\star=\rex\) with zero error, unit limiting fidelity, and \(\gplus(\tau) = J[\Id + \tanh(2J\tau)\tx + \sqrt2\sech(2J\tau)\tz]\).

\emph{A tie with positive error.}---Finally, for \(\delta>0\), \(\rv_0=(0,1,0)\), and pools \(\{\tx\}\) vs.\ \(\{\tx,\Id\}\), rotations about \(x\) preserve \(x=0\), so \(\alpha_\star=0\) and both yield \(-\delta y\tx\). Integrating \(\dot z=-2\delta(1-z^2)\) gives \(\rno=\rv_\star=(0,\sech(2\delta\tau),-\tanh(2\delta\tau))\) with \(\eord=\eloss_\star=J^2\), and both energies tend to \(-J_z-\delta>E_{0,-}\). Adding \(\Id\) guarantees local optimality for the chosen pool, whereas ground-state convergence depends on the resulting trajectory.

\section{Phase optimization for linear \texorpdfstring{$\mathrm H_4$}{H4} with off-diagonal singles}
\label{app:h4-phase}

For each spin \(\sigma\) and pair of orbitals \(p<q\), let \(T=c_{p\sigma}^\dagger c_{q\sigma}\). We retain only \(T+T^\dagger\) and \(\ii(T-T^\dagger)\), excluding independent orbital phase shifts. The zero-phase and joint fits use the columns \(-\ii\hat P_I\ketp\) and \(-\ii\Delta\hat P_I\ketp\), respectively. Both runs use the same 24 generators for the rotations and the occupation correction of \cref{subsec:h4-fixed-pools}.

\begin{figure}[htb]
    \centering
    \includegraphics[width=\columnwidth]{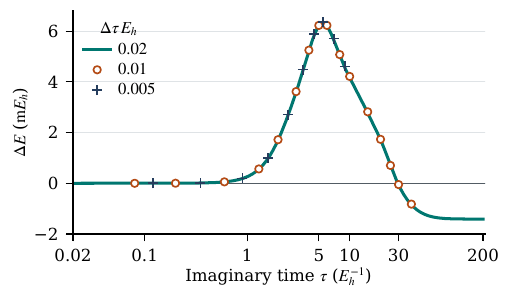}
    \caption{Energy difference \(\Delta E\) for linear \(\mathrm H_4\) after occupation correction. We plot the zero-phase energy minus the energy of the joint fit. Circles and crosses show selected points for smaller time steps through \(\tau=40\,E_h^{-1}\) and \(10\,E_h^{-1}\), respectively.}
    \label{fig:h4-phase}
\end{figure}

A linear combination of off-diagonal generators could still act as the identity on a particular state. Let \(\Aset_{\rm hop}\) be their real span, \(W_\Psi=\{-\ii\hat X\ketp:\hat X\in\Aset_{\rm hop}\}\) and \(q=-\ii\ketp\). With the real inner product,
\begin{equation}
\begin{aligned}
d_I(\Psi)&:=\min_{w\in W_\Psi}\|q-w\|,\\
\mathcal E_0-\mathcal E_\star
&=\frac{\langle\gzero\rangle_\Psi^2}{d_I(\Psi)^2}
\qquad \bigl(d_I(\Psi)>0\bigr).
\end{aligned}
\label{eq:h4-phase-distance}
\end{equation}
The projection of \(u=-\Delta\hat G\ketp\) onto \(W_\Psi\) is \(-\ii\gzero\ketp\). Since \(u\) is orthogonal to \(q\), its real inner product with the component of \(q\) perpendicular to \(W_\Psi\) is \(-\langle\gzero\rangle_\Psi\). Projecting onto this additional direction gives \cref{eq:h4-phase-distance}.

With \(\Delta\tau=0.02\,E_h^{-1}\), we find \(d_I>0.54\) at every step on both trajectories. Thus no combination of the generators acts as the identity on any sampled state. The fits agree initially because \(\langle\gzero\rangle_\Psi\) vanishes to numerical precision. For the state on the zero-phase trajectory at \(\tau=5\,E_h^{-1}\), joint optimization reduces the squared local error by \(1.92\times10^{-3}\,E_h^2\). Neither fitted tangent preserves all three occupations to first order there, so \cref{eq:energy-hierarchy} does not determine the energy ordering.

Before correction, occupation errors reached \(7.59\times10^{-4}\) for the zero-phase fit and \(8.64\times10^{-4}\) for the joint fit. Three correction iterations per step kept all four errors below \(5\times10^{-15}\) in both runs.

At \(\tau=5\,E_h^{-1}\), joint optimization raises the ground-state fidelity from \(0.66597\) to \(0.68235\). The three time steps in \cref{fig:h4-phase}, from largest to smallest, give \(\Delta E=6.19\), \(6.22\) and \(6.24\,\mathrm{m}E_h\) at this time. At the end of the run with the largest time step (\(\tau=200\,E_h^{-1}\)), the zero-phase energy is lower by \(1.41\,\mathrm{m}E_h\).

Setting the relative phase \(7\pi/20\) in \cref{eq:h4-feasible-initial-state} to zero leaves the occupations unchanged. Both fits then give the same energies to numerical precision through \(\tau=10\,E_h^{-1}\), where they reach \(-3.41209\,E_h\), below either run from the complex state. For a real state the constrained derivative is real in this basis. Only purely imaginary generators contribute to its zero-phase fit, and their expectations vanish.


\begin{thebibliography}{99}

\bibitem{Penz2025}
M.~Penz and R.~van Leeuwen,
Constrained search in imaginary time,
\href{https://doi.org/10.1103/g4ch-5x8m}{Phys. Rev. A \textbf{112}, 032815 (2025)}.

\bibitem{Levy1979}
M.~Levy,
Universal variational functionals of electron densities, first-order density matrices, and natural spin-orbitals and solution of the \(v\)-representability problem,
\href{https://doi.org/10.1073/pnas.76.12.6062}{Proc. Natl. Acad. Sci. USA \textbf{76}, 6062 (1979)}.

\bibitem{Ryabinkin2019}
I.~G.~Ryabinkin, S.~N.~Genin, and A.~F.~Izmaylov,
Constrained variational quantum eigensolver: Quantum computer search engine in the Fock space,
\href{https://doi.org/10.1021/acs.jctc.8b00943}{J. Chem. Theory Comput. \textbf{15}, 249 (2019)}.

\bibitem{Kuroiwa2021}
K.~Kuroiwa and Y.~O.~Nakagawa,
Penalty methods for a variational quantum eigensolver,
\href{https://doi.org/10.1103/PhysRevResearch.3.013197}{Phys. Rev. Research \textbf{3}, 013197 (2021)}.

\bibitem{Pemmaraju2022}
C.~D.~Pemmaraju and A.~Deshmukh,
Levy-Lieb embedding of density-functional theory and its quantum kernel: Illustration for the Hubbard dimer using near-term quantum algorithms,
\href{https://doi.org/10.1103/PhysRevA.106.042807}{Phys. Rev. A \textbf{106}, 042807 (2022)}.

\bibitem{Gard2020}
B.~T.~Gard, L.~Zhu, G.~S.~Barron, N.~J.~Mayhall, S.~E.~Economou, and E.~Barnes,
Efficient symmetry-preserving state preparation circuits for the variational quantum eigensolver algorithm,
\href{https://doi.org/10.1038/s41534-019-0240-1}{npj Quantum Inf. \textbf{6}, 10 (2020)}.

\bibitem{Motta2020}
M.~Motta, C.~Sun, A.~T.~K.~Tan, M.~J.~O'Rourke, E.~Ye, A.~J.~Minnich, F.~G.~S.~L.~Brand\~ao, and G.~K.-L.~Chan,
Determining eigenstates and thermal states on a quantum computer using quantum imaginary time evolution,
\href{https://doi.org/10.1038/s41567-019-0704-4}{Nat. Phys. \textbf{16}, 205 (2020)}.

\bibitem{Huang2023}
Y.~Huang, Y.~Shao, W.~Ren, J.~Sun, and D.~Lv,
Efficient quantum imaginary time evolution by drifting real-time evolution: An approach with low gate and measurement complexity,
\href{https://doi.org/10.1021/acs.jctc.3c00071}{J. Chem. Theory Comput. \textbf{19}, 3868 (2023)}.

\bibitem{McLachlan1964}
A.~D.~McLachlan,
A variational solution of the time-dependent Schr\"odinger equation,
\href{https://doi.org/10.1080/00268976400100041}{Mol. Phys. \textbf{8}, 39 (1964)}.

\bibitem{McArdle2019}
S.~McArdle, T.~Jones, S.~Endo, Y.~Li, S.~C.~Benjamin, and X.~Yuan,
Variational ansatz-based quantum simulation of imaginary time evolution,
\href{https://doi.org/10.1038/s41534-019-0187-2}{npj Quantum Inf. \textbf{5}, 75 (2019)}.

\bibitem{Yuan2019}
X.~Yuan, S.~Endo, Q.~Zhao, Y.~Li, and S.~C.~Benjamin,
Theory of variational quantum simulation,
\href{https://doi.org/10.22331/q-2019-10-07-191}{Quantum \textbf{3}, 191 (2019)}.

\bibitem{Gomes2021}
N.~Gomes, A.~Mukherjee, F.~Zhang, T.~Iadecola, C.-Z.~Wang, K.-M.~Ho, P.~P.~Orth, and Y.-X.~Yao,
Adaptive variational quantum imaginary time evolution approach for ground state preparation,
\href{https://doi.org/10.1002/qute.202100114}{Adv. Quantum Technol. \textbf{4}, 2100114 (2021)}.

\bibitem{Anuar2026}
A.~A.~Anuar, F.~Jamet, F.~Gironella, F.~\v{S}imkovic~IV, and R.~Rossi,
Operator-projected variational quantum imaginary time evolution,
\href{https://doi.org/10.1088/1751-8121/ae767d}{J. Phys. A: Math. Theor. \textbf{59}, 245301 (2026)}.

\bibitem{CuomoKrylov2026}
D.~Cuomo, L.~Cort Barrada, M.~Studzi\'nski, and R.~van Leeuwen,
Constrained quantum imaginary time in Krylov space,
\href{https://arxiv.org/abs/2611.07800}{arXiv:2611.07800} (2026).

\bibitem{Zoufal2021}
C.~Zoufal, A.~Lucchi, and S.~Woerner,
Variational quantum Boltzmann machines,
\href{https://doi.org/10.1007/s42484-020-00033-7}{Quantum Mach. Intell. \textbf{3}, 7 (2021)}.

\bibitem{Zoufal2023}
C.~Zoufal, D.~Sutter, and S.~Woerner,
Error bounds for variational quantum time evolution,
\href{https://doi.org/10.1103/PhysRevApplied.20.044059}{Phys. Rev. Applied \textbf{20}, 044059 (2023)}.

\bibitem{Provost1980}
J.-P.~Provost and G.~Vall\'ee,
Riemannian structure on manifolds of quantum states,
\href{https://doi.org/10.1007/BF02193559}{Commun. Math. Phys. \textbf{76}, 289 (1980)}.

\bibitem{Anandan1990}
J.~Anandan and Y.~Aharonov,
Geometry of quantum evolution,
\href{https://doi.org/10.1103/PhysRevLett.65.1697}{Phys. Rev. Lett. \textbf{65}, 1697 (1990)}.

\bibitem{Stokes2020}
J.~Stokes, J.~Izaac, N.~Killoran, and G.~Carleo,
Quantum natural gradient,
\href{https://doi.org/10.22331/q-2020-05-25-269}{Quantum \textbf{4}, 269 (2020)}.

\bibitem{Hackl2020}
L.~Hackl, T.~Guaita, T.~Shi, J.~Haegeman, E.~Demler, and J.~I.~Cirac,
Geometry of variational methods: dynamics of closed quantum systems,
\href{https://doi.org/10.21468/SciPostPhys.9.4.048}{SciPost Phys. \textbf{9}, 048 (2020)}.

\bibitem{Wang2026}
C.-C.~Wang, J.~Liebert, M.~Penz, and C.~Schilling,
Unified framework for functional theories of quantum systems,
\href{https://arxiv.org/abs/2606.06676}{arXiv:2606.06676} (2026).

\bibitem{Gluza2026}
M.~Gluza, J.~Son, B.~H.~Tiang, R.~Zander, R.~Seidel, Y.~Suzuki, Z.~Holmes, and N.~H.~Y.~Ng,
Double-bracket quantum algorithms for quantum imaginary-time evolution,
\href{https://doi.org/10.1103/rw81-k8vk}{Phys. Rev. Lett. \textbf{136}, 020601 (2026)}.

\bibitem{McMahon2026}
N.~A.~McMahon, M.~Pervez, and C.~Arenz,
Equating quantum imaginary time evolution, Riemannian gradient flows, and stochastic implementations,
\href{https://doi.org/10.1103/ht2m-1j91}{Phys. Rev. Research \textbf{8}, 023024 (2026)}.

\bibitem{Martinazzo2020}
R.~Martinazzo and I.~Burghardt,
Local-in-time error in variational quantum dynamics,
\href{https://doi.org/10.1103/PhysRevLett.124.150601}{Phys. Rev. Lett. \textbf{124}, 150601 (2020)}.

\bibitem{Lasser2022}
C.~Lasser and C.~Su,
Various variational approximations of quantum dynamics,
\href{https://doi.org/10.1063/5.0088265}{J. Math. Phys. \textbf{63}, 072107 (2022)}.

\bibitem{Chen2025}
M.~Chen, B.~Zhang, Q.~Zhuang, and J.~Liu,
An analytic theory of quantum imaginary time evolution,
\href{https://arxiv.org/abs/2510.22481}{arXiv:2510.22481} (2025).

\bibitem{Sun2021}
S.-N.~Sun, M.~Motta, R.~N.~Tazhigulov, A.~T.~K.~Tan, G.~K.-L.~Chan, and A.~J.~Minnich,
Quantum computation of finite-temperature static and dynamical properties of spin systems using quantum imaginary time evolution,
\href{https://doi.org/10.1103/PRXQuantum.2.010317}{PRX Quantum \textbf{2}, 010317 (2021)}.

\bibitem{Kamakari2022}
H.~Kamakari, S.-N.~Sun, M.~Motta, and A.~J.~Minnich,
Digital quantum simulation of open quantum systems using quantum imaginary-time evolution,
\href{https://doi.org/10.1103/PRXQuantum.3.010320}{PRX Quantum \textbf{3}, 010320 (2022)}.

\bibitem{Tuysuz2026}
C.~T\"uys\"uz, S.~Deconihout, E.~Rinaldi, and M.~Grossi,
Thermal state preparation with shallow quantum circuits,
\href{https://arxiv.org/abs/2611.32388}{arXiv:2611.32388} (2026).

\bibitem{Childs2021}
A.~M.~Childs, Y.~Su, M.~C.~Tran, N.~Wiebe, and S.~Zhu,
Theory of Trotter error with commutator scaling,
\href{https://doi.org/10.1103/PhysRevX.11.011020}{Phys. Rev. X \textbf{11}, 011020 (2021)}.

\bibitem{Sinitskiy2010}
A.~V.~Sinitskiy, L.~Greenman, and D.~A.~Mazziotti,
Strong correlation in hydrogen chains and lattices using the variational two-electron reduced density matrix method,
\href{https://doi.org/10.1063/1.3459059}{J. Chem. Phys. \textbf{133}, 014104 (2010)}.

\bibitem{Marie2021}
A.~Marie, F.~Kossoski, and P.-F.~Loos,
Variational coupled cluster for ground and excited states,
\href{https://doi.org/10.1063/5.0060698}{J. Chem. Phys. \textbf{155}, 104105 (2021)}.

\bibitem{Bertels2022}
L.~W.~Bertels, H.~R.~Grimsley, S.~E.~Economou, E.~Barnes, and N.~J.~Mayhall,
Symmetry breaking slows convergence of the ADAPT variational quantum eigensolver,
\href{https://doi.org/10.1021/acs.jctc.2c00709}{J. Chem. Theory Comput. \textbf{18}, 6656 (2022)}.

\bibitem{Zheng2023}
M.~Zheng, B.~Peng, N.~Wiebe, A.~Li, X.~Yang, and K.~Kowalski,
Quantum algorithms for generator coordinate methods,
\href{https://doi.org/10.1103/PhysRevResearch.5.023200}{Phys. Rev. Research \textbf{5}, 023200 (2023)}.

\bibitem{Hehre1969}
W.~J.~Hehre, R.~F.~Stewart, and J.~A.~Pople,
Self-consistent molecular-orbital methods. I. Use of Gaussian expansions of Slater-type atomic orbitals,
\href{https://doi.org/10.1063/1.1672392}{J. Chem. Phys. \textbf{51}, 2657 (1969)}.

\bibitem{Tsuchimochi2023}
T.~Tsuchimochi, Y.~Ryo, S.~L.~Ten-no, and K.~Sasasako,
Improved algorithms of quantum imaginary time evolution for ground and excited states of molecular systems,
\href{https://doi.org/10.1021/acs.jctc.2c00906}{J. Chem. Theory Comput. \textbf{19}, 503 (2023)}.

\bibitem{Harris2020}
C.~R.~Harris \textit{et al.},
Array programming with NumPy,
\href{https://doi.org/10.1038/s41586-020-2649-2}{Nature \textbf{585}, 357 (2020)}.

\bibitem{Virtanen2020}
P.~Virtanen \textit{et al.} (SciPy 1.0 Contributors),
SciPy 1.0: Fundamental algorithms for scientific computing in Python,
\href{https://doi.org/10.1038/s41592-019-0686-2}{Nat. Methods \textbf{17}, 261 (2020)}.

\bibitem{Robledo2011}
L.~M.~Robledo and G.~F.~Bertsch,
Application of the gradient method to Hartree-Fock-Bogoliubov theory,
\href{https://doi.org/10.1103/PhysRevC.84.014312}{Phys. Rev. C \textbf{84}, 014312 (2011)}.

\bibitem{Gigena2020}
N.~Gigena, M.~Di Tullio, and R.~Rossignoli,
One-body entanglement as a quantum resource in fermionic systems,
\href{https://doi.org/10.1103/PhysRevA.102.042410}{Phys. Rev. A \textbf{102}, 042410 (2020)}.

\end{thebibliography}
\end{document}